# Beyond Composition: Orientation-Controlled Band-Edge Engineering in van der Waals Heterostructures

**Umm-e-Hani[1,2] and Agnieszka Beata Kuc[1,2,*]**

[1] Center for Advanced Systems Understanding, Conrad-Schiedt-Straße 20, 02826, Görlitz, Germany
[2] Helmholtz-Zentrum Dresden-Rossendorf, HZDR, Bautzner Landstrasse 400, 01328 Dresden, Germany

*Author to whom any correspondence should be addressed.

**E-mail:** a.kuc@hzdr.de

**Keywords:** 2D van der Waals heterostructures, interface orientation, band-edge engineering, type-II band alignment, DFT

## Abstract

The intrinsic structural asymmetry of two-dimensional semiconductors offers an additional degree of freedom for engineering the electronic properties of van der Waals heterostructures. Using first-principles calculations, we investigate $MX_2/M'AN_3$ heterostructures composed of $MoS_2$ or $WS_2$ and asymmetric $NbGeN_3$ or $TaGeN_3$ monolayers in two interface orientations. All investigated systems are dynamically stable and exhibit spatially and momentum-indirect type-II band alignment, with band gaps ranging from 0.96 to 2.02 eV. While the electron affinity is primarily governed by the nitride constituent, reversing its orientation reduces the band gap, ionization potential, and calculated work function by up to 283, 264, and 377 meV, respectively, while largely preserving the electron affinity and spin–orbit-induced valence-band splitting. The resulting tunability of absolute band-edge positions, together with broad visible and ultraviolet optical absorption, offers prospects for optoelectronic and photocatalytic applications. Our findings establish interface orientation as an effective design parameter for selective band-edge engineering in van der Waals heterostructures.

## 1. Introduction

The assembly of two-dimensional (2D) materials into van der Waals (vdW) heterostructures (HS) has emerged as a powerful strategy for engineering electronic and optical properties beyond those available in their individual layers [1,2]. Among the broad range of 2D materials, transition-metal dichalcogenides (TMDCs), with the general formula $MX_2$ (M = transition metal; X = S, Se, Te), have attracted particular attention due to their diverse electronic properties, strong light–matter interactions, and coupled spin and valley degrees of freedom [3–5]. Over the past decade, vdW HS composed of different TMDC monolayers have been extensively investigated, demonstrating remarkable potential for tailoring band alignments, controlling interlayer charge and energy transfer, generating interlayer excitons, and engineering electronic states through moiré potentials [6–10]. Although HS combining TMDCs with graphene and hexagonal boron nitride (h-BN) have also been widely explored, the integration of TMDCs with families of other inorganic 2D semiconductors remains comparatively less studied. Expanding the stoichiometry and structural diversity of the constituent monolayers, particularly by combining materials with distinct symmetries, surface chemistries, and intrinsic electrostatic properties, offers new opportunities to control interfacial phenomena and realize functionalities beyond those of TMDC-based HS.

Recently, new inorganic layered materials, namely $MoSi_2N_4$ and $WSi_2N_4$, were experimentally realized by chemical vapor deposition, what gave rise to the family of 2D materials with the general formula $MA_2Z_4$ (M = transition metal; A = Si, Ge; Z = N, P, As) [11]. In contrast to the three-atomic-layer structure of conventional TMDC monolayers, $MA_2Z_4$ materials possess a septuple-atomic-layer architecture that can be regarded as an $MZ_2$ layer sandwiched between two AZ layers. Their structural and compositional versatility gives rise to a broad spectrum of physical properties, ranging from semiconducting and metallic behavior to magnetism, superconductivity, and nontrivial band topology [12–15]. Recent advances, including the wafer-scale synthesis of semiconducting $MoSi_2N_4$ monolayers, further highlight the technological potential of this emerging material family [16]. In our previous work, we systematically investigated the electronic, excitonic, and spin–valley properties of $MSi_2Z_4$ monolayers, revealing their potential for optoelectronic applications [17]. Beyond the intrinsic properties of isolated monolayers, considerable efforts have been devoted to exploring $MA_2Z_4$ materials as building blocks for vdW HS. In particular, the integration of $MoSi_2N_4$ and $WSi_2N_4$ with conventional and Janus TMDCs has been theoretically investigated, revealing diverse band alignments and opportunities for tailoring interfacial electronic properties for nanoelectronic, optoelectronic, and energy-conversion applications [18,19]. These developments motivate us to explore structural derivatives of the $MA_2Z_4$ family whose reduced symmetry and intrinsic polarity could provide additional degrees of freedom in HS engineering.

A particularly promising extension of the $MA_2Z_4$ family is provided by monolayers with the general formula $MAZ_3$. Their nitride representatives, $MAN_3$ (M = V, Nb, Ta; A = Si, Ge), can be constructed by passivating only one side of an $MN_2$ monolayer with an AN layer, rather than both sides as in $MA_2N_4$ structures. The resulting quintuple-atomic-layer architecture features chemically inequivalent surfaces and broken out-of-plane mirror symmetry, giving rise to an intrinsic electric dipole perpendicular to the monolayer. Using first-principles calculations, Zhu et al. [20] predicted 22 stable polar and semiconducting $MAN_3$ monolayers, approximately half of which possess direct band gaps. Selected members of this family were further predicted to possess high hole mobilities on the order of $10^4$ $cm^2$ $V^{-1}$ $s^{-1}$ and favorable optical absorption. The coexistence of semiconducting properties, intrinsic polarity, and structural asymmetry distinguishes $MAN_3$ monolayers from their mirror-symmetric $MA_2N_4$ counterparts, making them particularly attractive for orientation-dependent interface engineering.

Beyond the properties of isolated monolayers, the potential of $MAN_3$-based interfaces has recently been demonstrated theoretically in $VSiN_3/Sc_2CO_2$ vdW HS, where polarization-controlled interlayer charge transfer was shown to modify the electronic and magnetic properties of $VSiN_3$ [21]. Combining $MAN_3$ monolayers with conventional TMDCs represents a complementary and highly unexplored approach to engineering electronic and optical properties at interfaces between various families of 2D semiconductors. Of particular interest is the intrinsic out-of-plane asymmetry of $MAN_3$ monolayers, which allows two structurally, chemically, and electrostatically inequivalent interface configurations to be realized for a given combination of constituent materials. Reversing the orientation of the $MAN_3$ monolayer relative to the TMDC simultaneously alters the interfacial chemical environment and the relative direction of its intrinsic electric dipole. The interplay between these effects and interlayer electronic coupling may significantly influence band-edge positions, band alignments, charge redistribution, and optical responses. Consequently, the relative orientation of the constituent monolayers provides an additional degree of freedom for tailoring HS properties without modifying their chemical composition. Despite the growing interest in $MA_2Z_4$-based HS and the promising properties predicted for $MAN_3$ monolayers, the combined effects of material composition and interface orientation on the electronic and optical properties of TMDC/$MAN_3$ HS remain insufficiently understood.

In this work, we employ density functional theory calculations to systematically investigate a series of $MX_2/M'AN_3$ vdW HS, where M and $M'$ denote transition metal atoms of the respective constituent monolayers and A is Si or Ge. For each material combination, two inequivalent interface configurations were considered by reversing the orientation of the intrinsically asymmetric $M'AN_3$ monolayer relative to the TMDC. We examined the structural stability, electronic band structures, interfacial band alignments, and optical absorption of the resulting HS, with emphasis on the influence of material composition and interface orientation on their electronic and optical characteristics. By extending heterostructure engineering beyond the extensively studied TMDC/TMDC and previously investigated TMDC/$MA_2Z_4$ systems, this study aims to understand fundamental structure–property relationships in HS incorporating intrinsically polar 2D nitrides and to assess their potential as building blocks for electronic and optoelectronic applications.

## 2. Methodology

All density functional theory (DFT) calculations were performed using the Vienna Ab initio Simulation Package (VASP) [22]. The interactions between the valence electrons and ionic cores were described using the projector augmented-wave (PAW) method [23,24], while the exchange–correlation energy was treated within the generalized gradient approximation (GGA) using the Perdew–Burke–Ernzerhof (PBE) functional [25]. Long-range dispersion interactions were accounted for using Grimme's DFT-D3 correction [26]. A plane-wave kinetic energy cutoff of 500 eV was employed throughout the calculations. To minimize spurious interactions between periodic images, a vacuum region of at least 15 Å was introduced along the out-of-plane direction. The Brillouin zone was sampled using a $\Gamma$-centered $6 \times 6 \times 1$ $k$-point mesh for structural optimizations and electronic structure calculations. The structures were relaxed until the residual forces acting on each atom were below 0.02 eV Å$^{-1}$, with an electronic energy convergence threshold of $10^{-4}$ eV.

To improve the description of the electronic band structures and band gaps, additional calculations were performed using the Heyd–Scuseria–Ernzerhof hybrid functional (HSE06) [27,28], including spin–orbit coupling (SOC). Band-decomposed charge densities were calculated at the PBE level without SOC to analyze the spatial localization of the electronic states within the constituent monolayers. Atomic structures and real-space charge density distributions were visualized using the VESTA software [29].

The dynamical stability of the investigated structures was assessed through phonon dispersion calculations. Interatomic force constants were obtained using density functional perturbation theory (DFPT) as implemented in VASP, employing $4 \times 4 \times 1$ supercells. The phonon dispersion relations were subsequently constructed using the PHONOPY package [30].

Work functions and absolute band-edge positions were determined from the planar-averaged electrostatic potential along the out-of-plane ($z$) direction. The vacuum energy was extracted from the plateau of the electrostatic potential in the vacuum region, and the work function was calculated as the difference between the vacuum energy and the Fermi energy. The valence band maximum (VBM) and conduction band minimum (CBM) were referenced to the corresponding vacuum energy to establish absolute band-edge positions and assess the band alignments of the constituent monolayers. The electrostatic potential profiles and charge density distributions were analyzed using the VASPKIT package [31].

## 3. Results and Discussion

### 3.1 Structural and electronic properties of the constituent monolayers

To investigate structural and electronic properties of $MX_2/M'AN_3$ vdW HS, we first examined their constituent monolayers, namely $MoS_2$, $WS_2$, $NbGeN_3$, and $TaGeN_3$ (Figures 1a and b). The nitride monolayers were selected based on the recent computational investigation of the $M'AN_3$ family by Zhu et al. [20], which identified these materials as direct-band-gap semiconductors with lattice parameters closely matching those of semiconducting TMDCs. Although both material families can adopt different structural polytypes, we focus on their energetically most favorable configurations, corresponding to the $H$ phase of $MX_2$ and the $T$ phase of $M'AN_3$ monolayers. The optimized in-plane lattice parameters are 3.166, 3.170, 3.128, and 3.117 Å for $MoS_2$, $WS_2$, $NbGeN_3$, and $TaGeN_3$, respectively, in agreement with previously reported values [20,32,33]. The lattice mismatch between the TMDC and nitride monolayers ranges from approximately 1.2 to 1.7%, allowing the corresponding HS to be represented using commensurate primitive unit cells.

The calculated electronic band structures (Figure S1) reveal that all four monolayers are direct-band-gap semiconductors. While the VBM and CBM of $MoS_2$ and $WS_2$ are located at the high-symmetry $K$ point, those of $NbGeN_3$ and $TaGeN_3$ occur at the $\Gamma$ point. The corresponding HSE06+SOC band gaps are 2.11, 2.01, 2.48, and 3.09 eV, respectively, consistent with previous theoretical investigations [20,34,35]. The vacuum-referenced band-edge positions of the isolated monolayers (Figure S2 and Table S1) reveal a staggered alignment between the TMDC and nitride monolayers. The TMDC monolayers exhibit higher-energy valence-band edges, whereas the nitride monolayers possess lower-energy conduction-band edges, suggesting the possibility of formation of type-II HS. Furthermore, the chemical compositions and the intrinsic structural asymmetry of the nitride monolayers provide complementary degrees of freedom for engineering the electronic properties of the resulting HS. These characteristics motivated us to investigate both interface orientations and their influence on the structural and electronic properties.

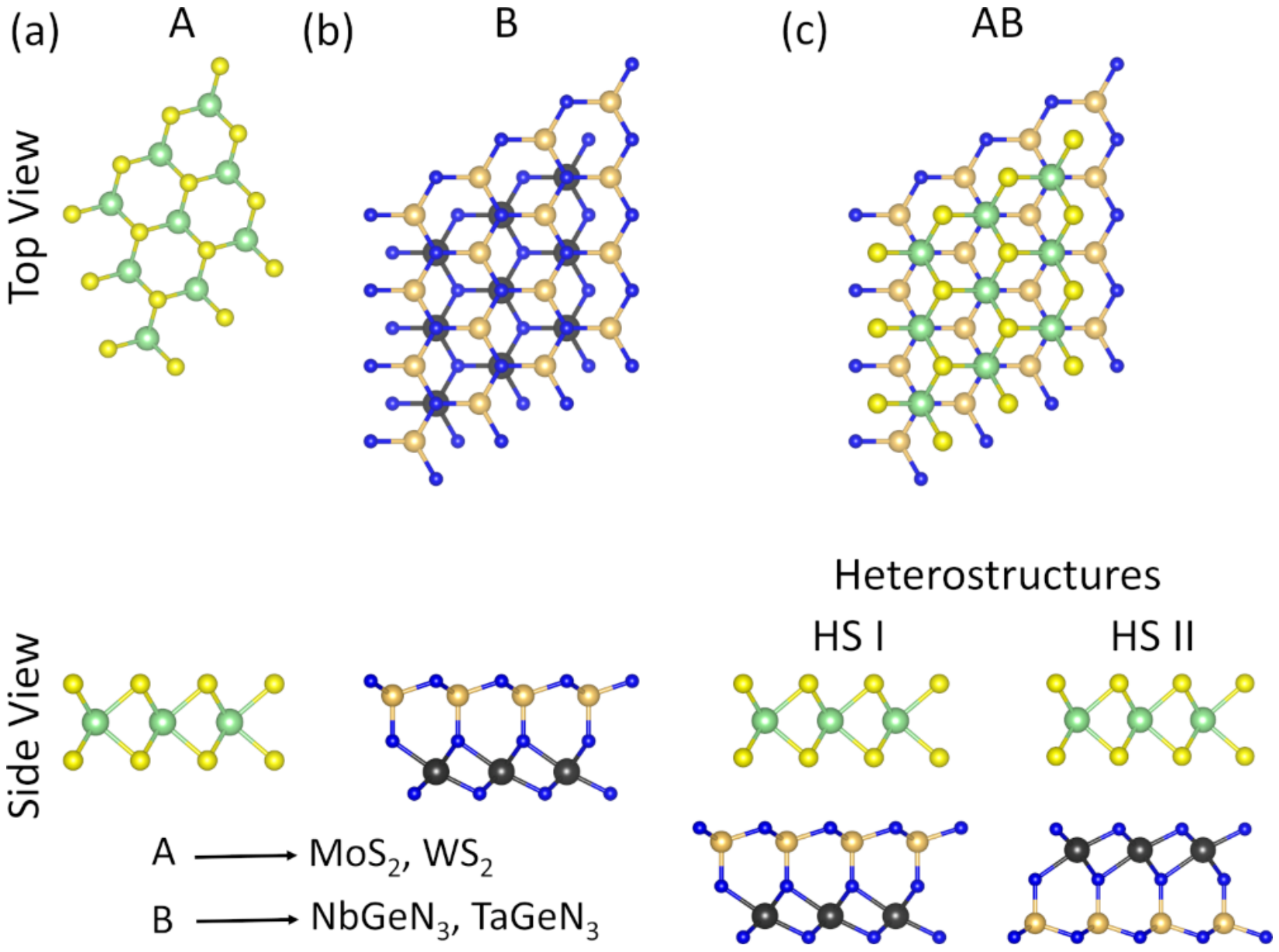

**Figure 1**. (a,b) Top and side views of relaxed atomic structures of (a) $MX_2$ ($MoS_2$, $WS_2$) and (b) $MAN_3$ ($NbGeN_3$, $TaGeN_3$) monolayers. (c) Top and side views of relaxed atomic $MX_2/MAN_3$ HS in two different stacking configurations. (Color codes: Mo/W atoms in green, Nb/Ta atoms in black, Ge atoms in orange, N atoms in blue, and S atoms in yellow).

### 3.2 Structural properties and stability of the heterostructures

Four $MX_2/M'AN_3$ material combinations were constructed from the constituent monolayers. Owing to the structural asymmetry of the $M'AN_3$ monolayers, two inequivalent interface orientations, denoted HS I and HS II, were considered for each material combination (Figure 1c), resulting in eight distinct HS. The optimized in-plane lattice parameters and interlayer distances are summarized in Table S1. Upon HS formation, the TMDC monolayers undergo compressive strains of 0.85–1.26%, whereas the nitride monolayers experience smaller tensile strains of 0.26–0.48%. Consequently, the equilibrium lattice parameters of the HS are consistently closer to those of the isolated nitride monolayers. The small residual strains suggest good structural compatibility between the two material families. Reversing the orientation of the asymmetric nitride monolayer systematically increases the equilibrium interlayer separation in all investigated heterostructures. While this increase amounts to 0.124–0.130 Å for the $NbGeN_3$-based systems, it reaches 0.156–0.252 Å for their $TaGeN_3$-based counterparts. The largest structural response is observed for $WS_2/TaGeN_3$. These differences reveal a composition-dependent sensitivity of the interface geometry to the orientation of the nitride monolayer, which may have implications for the interlayer electronic interactions discussed in the following sections.

The total energy differences between HS I and HS II range from 0.9 to 4.8 meV, with HS I being consistently more favorable. These small energetic differences indicate that both interface orientations are energetically competitive. Furthermore, the calculated phonon dispersion relations (Figure S3) exhibit no appreciable imaginary frequencies, apart from minor deviations in the vicinity of the $\Gamma$ point, supporting the dynamical stability of both configurations. No significant orientation-dependent differences are observed in their vibrational properties.

### 3.3 Composition- and orientation-dependent electronic properties

The layer-projected electronic band structures and band-decomposed partial charge densities of the representative $MoS_2/NbGeN_3$ HS are shown in Figure 2 for both interface orientations, HS I and HS II (see Figure S4 for $MoS_2/TaGeN_3$ HS). In contrast to the direct-band-gap character of the isolated monolayers, the resulting HS exhibit indirect band gaps, with the VBM located at the $K$ point and the CBM at the $\Gamma$ point. The layer projections reveal that the VBM originates predominantly from $MoS_2$, whereas the CBM is associated with $NbGeN_3$, confirming the type-II band alignment anticipated from the electronic properties of the isolated monolayers.

The calculated band gaps of $MoS_2/NbGeN_3$ are 1.46 and 1.38 eV for HS I and HS II, respectively. Despite this difference, the electronic band dispersions remain largely similar for both interface orientations and retain the characteristic features of the constituent monolayers, indicating relatively weak interlayer electronic hybridization at the band edges. This interpretation is further supported by the band-decomposed partial charge densities. The VBM at the $K$ point is predominantly localized within the TMDC monolayer, whereas the CBM at $\Gamma$ is confined to the nitride monolayer, with a pronounced contribution from its Nb-containing side, irrespective of the interface orientation. Consequently, the heterostructures exhibit both spatial and momentum-space separation of the band-edge states. Such a combination may suppress direct electron–hole recombination and is potentially beneficial for optoelectronic and photocatalytic applications [10,36].

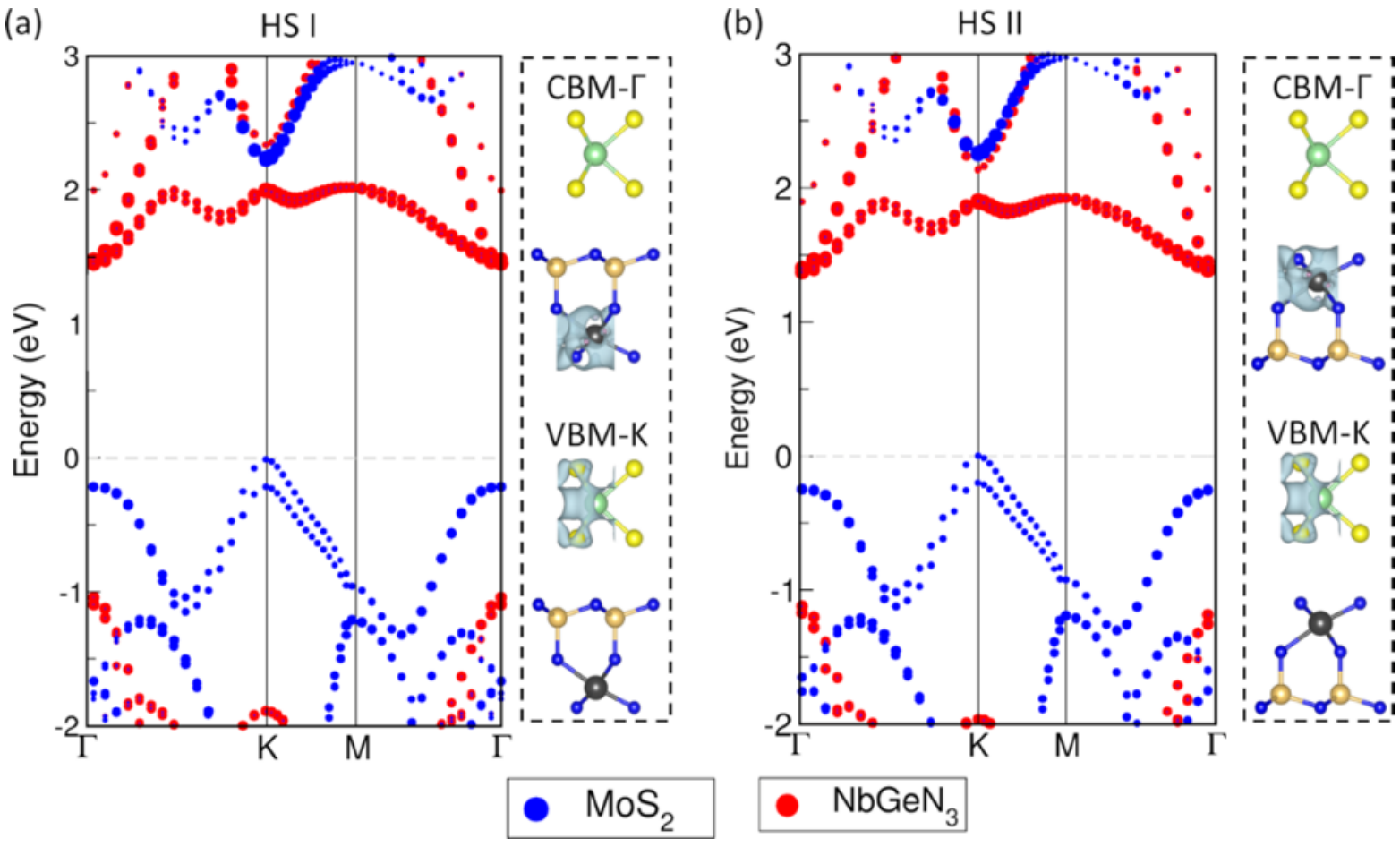

**Figure 2.** Layer-projected electronic band structures and partial charge density plots of $MoS_2/NbGeN_3$ in (a) HS I and (b) HS II forms. The Fermi level is set at the valence band and shifted to zero energy. Partial charge densities for the CBM and VBM highlight spatial charge separation across layers, indicating type-II band alignment and spatial separation of electrons and holes.

To assess the influence of chemical stoichiometry, Figure 3 shows the band structures of all other HS I $MoS_2/NbGeN_3$, $WS_2/NbGeN_3$, and $WS_2/TaGeN_3$ systems (for HS II, see Figure S5). Substitution of either the transition metal in the TMDC layer (Mo → W) or in the nitride layer (Nb → Ta) provides an effective means of modifying the band gap, absolute band-edge positions, and spin–orbit-induced valence-band splitting. Across all investigated HS, the electronic band gaps range from 0.96 to 2.02 eV (Table S1 and Figure S6). For a given nitride constituent and interface orientation, the Mo-based HS exhibit larger band gaps than their W-based counterparts. Similarly, replacing Nb with Ta systematically increases the band gap. Importantly, the momentum- and layer-indirect type-II band alignment is preserved across all material combinations and interface orientations.

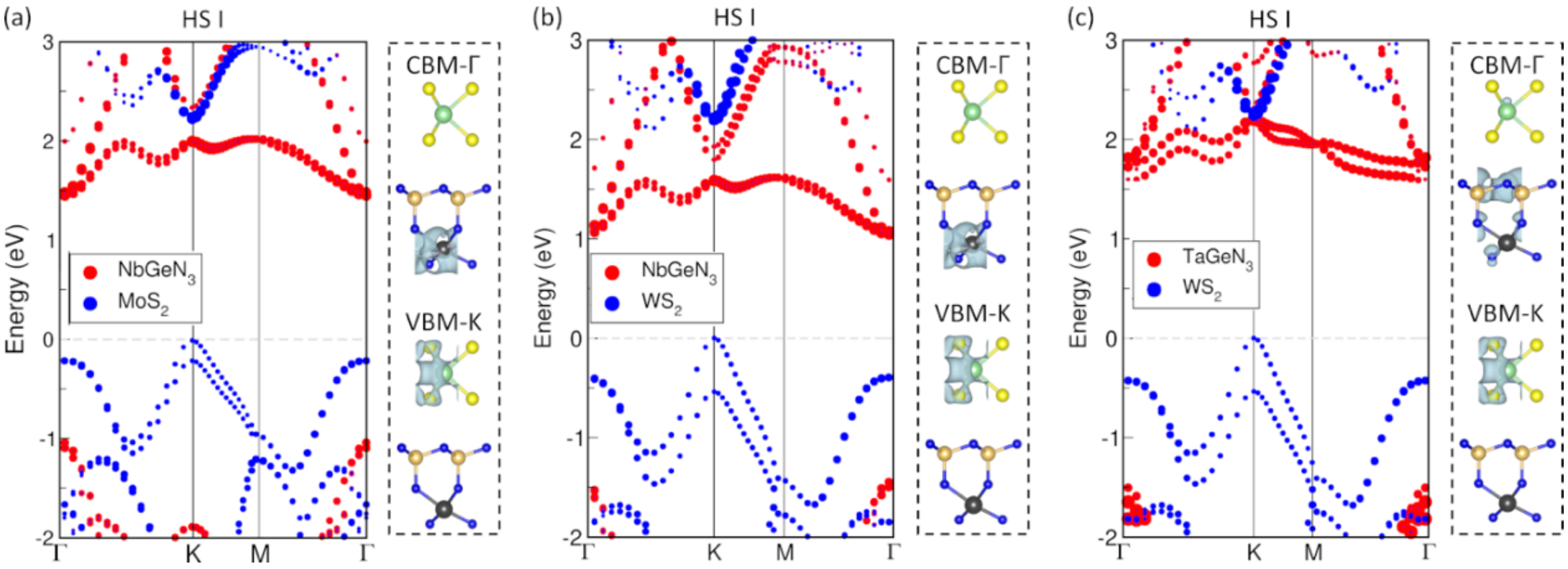

**Figure 3.** Layer-projected electronic band structures and partial charge density plots for (a) $MoS_2/NbGeN_3$, (b) $WS_2/NbGeN_3$, and (c) $WS_2/TaGeN_3$ in HS I configuration. The Fermi level was set at the valence band and shifted to zero. Band edge modulation and charge localization demonstrate the effects of material substitution on electronic properties while preserving type-II alignment.

Beyond elemental tuning, reversing the orientation of the structurally asymmetric nitride monolayer provides an additional degree of freedom for electronic band-gap engineering. In all investigated systems, HS II exhibits a smaller band gap than HS I. However, the magnitude of this reduction depends strongly on the chemical composition of the nitride monolayer. While the band-gap reduction amounts to approximately 85 meV for the $NbGeN_3$-based HS, it reaches 270–283 meV for the $TaGeN_3$-based systems. To elucidate the origin of this behavior, we examine the vacuum-referenced band-edge positions (Table S1). Upon reversing the interface orientation, the CBM remains nearly unchanged, with energy shifts not exceeding 27 meV. In contrast, the VBM systematically shifts towards higher energies, by 105–113 meV in the $NbGeN_3$-based HS and 256–264 meV in their $TaGeN_3$-based counterparts. The orientation-dependent reduction of the band gap thus originates predominantly from the upward shift of the TMDC-derived valence-band edge (see Figure S7). Comparison with the isolated monolayers further reveals that the VBM shifts towards lower energies in HS I by 50-178 meV and towards higher energies by 48-98 meV in HS II, whereas the CBM remains within approximately 25 meV of its position in the corresponding isolated nitride monolayer. Remarkably, the magnitude of the orientation-induced VBM shift depends primarily on the chemical composition of the adjacent nitride monolayer rather than on that of the TMDC itself. These results demonstrate that the composition and orientation of the $M'AN_3$ monolayer enable selective modulation of the TMDC-derived valence-band edge while largely preserving the nitride-derived conduction-band edge. The observed energy shifts occur alongside systematic changes in the interlayer separation, suggesting an interplay between the interface geometry and its electronic environment.

Another characteristic feature of the investigated HS is the preservation of the spin–orbit-induced valence-band splitting of the TMDC monolayers at the $K$ point [37,38]. The calculated valence-band splittings, $\Delta_V$, are summarized in Figure S8, together with the corresponding values for the isolated TMDC monolayers. The values range from 199 to 202 meV for the Mo-based HS and from 534 to 539 meV for their W-based counterparts, reflecting the stronger spin–orbit coupling associated with W. Substitution of Nb with Ta reduces $\Delta_V$ by 2 and 4 meV in the Mo- and W-based HS, respectively, whereas reversing the interface orientation consistently results in a reduction of only 1 meV. These variations are negligible compared with the pronounced orientation-dependent shifts of the VBM. Thus, the interface orientation enables selective tuning of the absolute valence-band-edge energies while essentially preserving the intrinsic spin–orbit splitting of the TMDC monolayers. Together with the predominantly layer-localized electronic states, this result further supports the relatively weak electronic hybridization between the constituent monolayers. Although the fundamental band gaps of the HS are indirect, the preservation of the TMDC-derived electronic states at the $K$ and $K'$ valleys suggests that their characteristic valley-dependent optical properties may be retained in higher-energy direct transitions. Establishing the corresponding optical selection rules and excitonic properties would, however, require an explicit analysis of the optical transition matrix elements and electron–hole interactions (beyond the scope of the present work). Note, however, that in order to host a stable excitonic state, the dispersion of its electron and hole band energy difference $E_m(k)-E_n(k)$, (n in valence and m in conduction bands) must have a local minimum in the reciprocal space. We used the calculated band structures to check that this condition is fulfilled between VBM and CBM (A) as well as VBM-1 and CBM+1 (B) for all the considered HS (Figure S9). All energy differences show well-defined local minima, independent of the interface orientation, thus showing potential for future excitonic property investigations.

### 3.4 Electrostatic properties and absolute electronic energy levels

To further characterize the electronic properties of the heterostructures and their dependence on the interface orientation, we analyzed the planar-averaged electrostatic potentials along the out-of-plane direction. These profiles provide a vacuum reference for determining the absolute electronic energy levels in the electrostatic environment of the constituent monolayers [18,39]. Within the adopted electronic-structure approximation, the ionization potential (IP), electron affinity (EA), and work function ($\Phi$) are obtained as:

$$\mathbf{IP} = \boldsymbol{E}_{\mathbf{vac}} - \boldsymbol{E}_{\mathbf{VBM}} \quad (1)$$

$$\mathbf{EA} = \boldsymbol{E}_{\mathbf{vac}} - \boldsymbol{E}_{\mathbf{CBM}} \quad (2)$$

$$\mathbf{\Phi} = \boldsymbol{E}_{\mathbf{vac}} - \boldsymbol{E}_{\mathbf{F}} \quad (3)$$

where $E_{vac}$ is the reference vacuum level, $E_{VBM}$ and $E_{CBM}$ are valence band maximum and conduction band minimum, respectively, while $E_F$ is the Fermi level. While IP and EA characterize the absolute positions of the valence- and conduction-band edges, the $\Phi$ additionally depends on the position of $E_F$.

Figure 4 compares the planar-averaged electrostatic potential profiles of the representative $MoS_2/NbGeN_3$ HS in the two interface orientations. Although the local potential profiles reflect the distinct atomic arrangements at the interfaces, their overall characteristics remain similar. The calculated work function decreases from 6.07 eV for HS I to 5.89 eV for HS II, demonstrating that reversing the orientation of the nitride monolayer modifies the energy required for electron extraction. Similar behavior is observed for other combinations, for which the work function decreases upon reversing the interface orientation from HS I to HS II. The corresponding electrostatic potential profiles of the individual layers are shown in Figure S10, while the remaining systems are shown in Figures 5, S11 and S12. The W-based interfaces have in general lower work functions than the Mo-based counterparts.

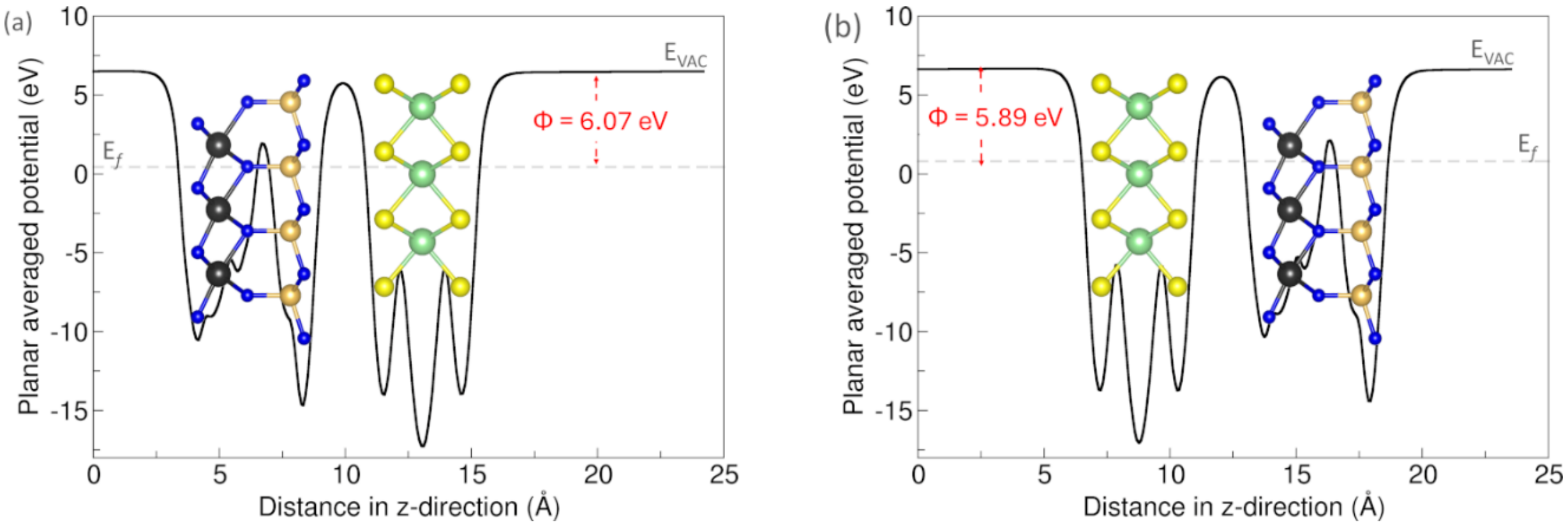

**Figure 4.** Planar-averaged electrostatic potential profiles along the z-direction and the work function values for $MoS_2/NbGeN_3$ in (a) HS I and (b) HS II forms. The interfacial built-in electric fields are evident from the potential shifts across layers.

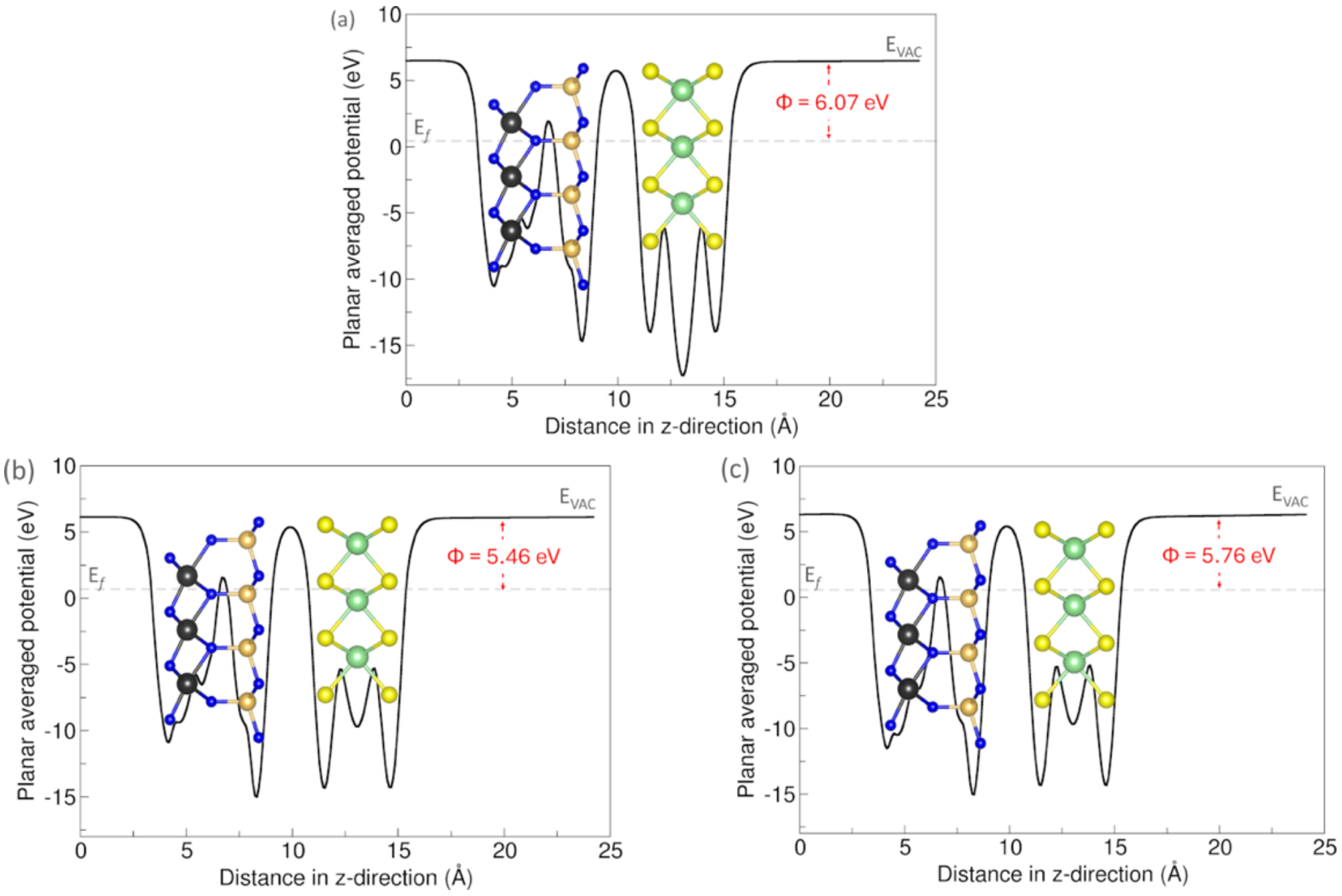

**Figure 5.** Planar-averaged electrostatic potential profiles along the z-direction and the work function values for HS I interfaces of (a) $MoS_2/NbGeN_3$, (b) $WS_2/NbGeN_3$, and (c) $WS_2/TaGeN_3$. The potential drop highlights charge redistribution effects and the directionality of built-in electric fields across the HS.

A systematic comparison of the calculated ionization potentials, electron affinities, and work functions is shown in Figure 6a–c, with the corresponding numerical values summarized in Table S2. The isolated nitride monolayers exhibit substantially larger IPs (7.33–7.50 eV) and EAs (4.39–4.83 eV) than their TMDC counterparts (5.82–6.25 and 3.78–4.13 eV, respectively). These differences are consistent with the staggered band-edge alignment of the isolated monolayers discussed above.

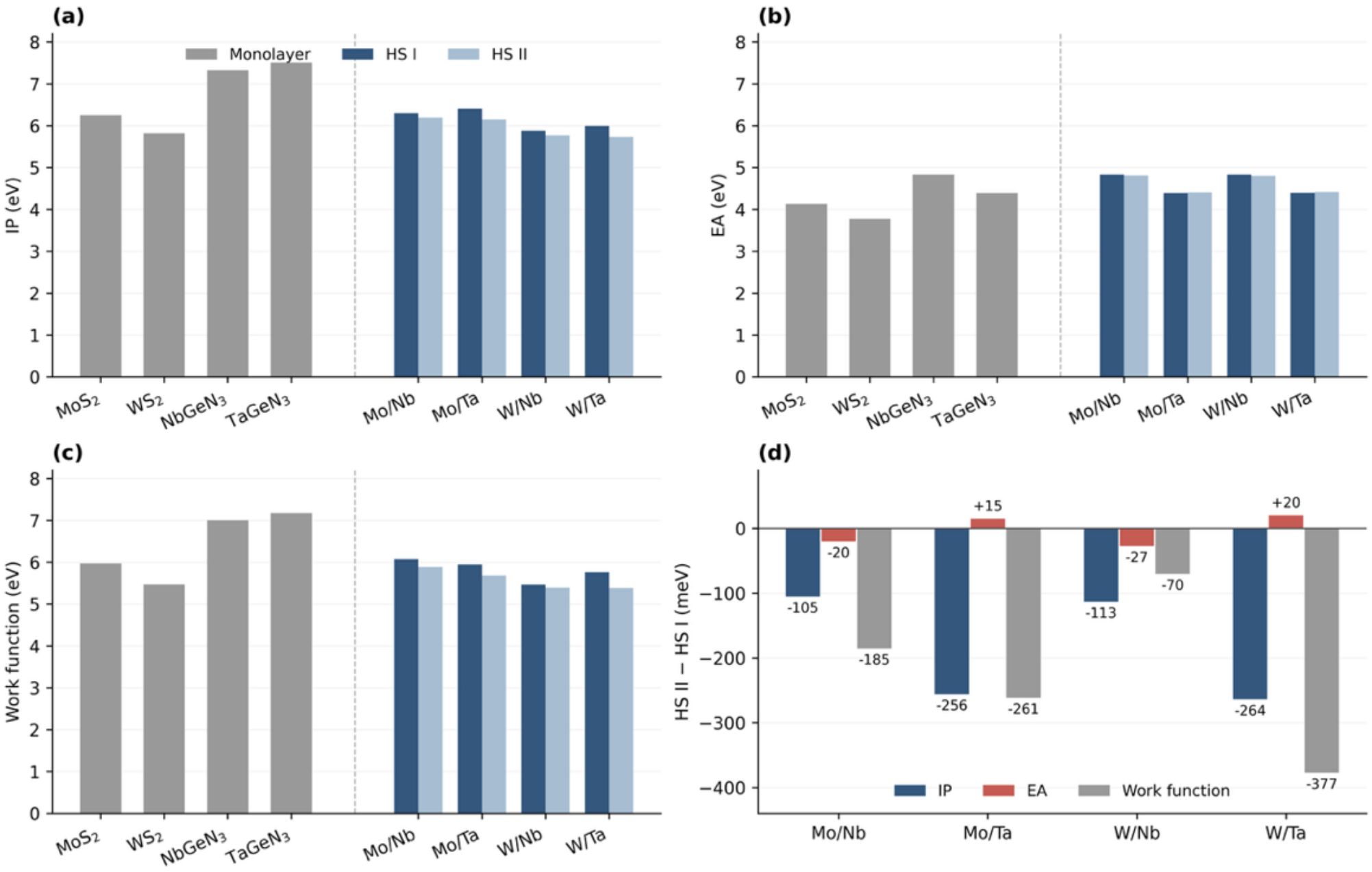

**Figure 6.** Comparison of the (a) ionization potentials (IP), (b) electron affinities (EA), and (c) work functions ($\Phi$) of the isolated $MX_2$ and $M'AN_3$ monolayers and their corresponding vdW HS, calculated at the HSE06+SOC level. Grey bars represent the isolated monolayers, whereas dark and light blue bars correspond to interface orientations HS I and HS II, respectively. (d) Orientation-induced changes in IP, EA, and $\Phi$, defined as the difference between HS II and HS I. Reversing the orientation of the asymmetric nitride monolayer predominantly modifies the IP and calculated $\Phi$, while the EA is almost unaffected.

Upon HS formation, the EAs remain remarkably close to those of the corresponding isolated nitride monolayers, with deviations not exceeding 25 meV. The $NbGeN_3$-based HS exhibit EAs of 4.81–4.84 eV, whereas those of the $TaGeN_3$-based systems range from 4.39 to 4.41 eV (Figure 6b). Replacing Nb with Ta thus reduces these values by approximately 0.39–0.45 eV, depending on the TMDC constituent and interface orientation. The EA is therefore primarily governed by the chemical composition of the nitride monolayer and is only weakly affected by the TMDC layer or the interface orientation. In contrast, the IPs of the HS remain close to those of the corresponding TMDC monolayers but exhibit a pronounced dependence on the interface orientation (Figure 6a). For HS I, the IPs increase relative to those of the isolated TMDC monolayers by 50–178 meV, whereas for HS II they decrease by 48–98 meV. Consequently, the two interface orientations shift the TMDC-derived valence-band edge in opposite directions relative to that of the isolated monolayer. The orientation-induced changes in the absolute electronic energy levels are summarized in Figure 6d. Reversing the orientation of the nitride monolayer reduces the IPs by 105–113 meV in the $NbGeN_3$-based HS and by 256–264 meV in their $TaGeN_3$-based counterparts. In contrast, the corresponding changes in EA do not exceed 27 meV. Remarkably, although the VBM is predominantly localized within the TMDC monolayer, the magnitude of its orientation-dependent energy shift strongly depends on the elemental composition of the adjacent nitride monolayer. The stronger response observed for the $TaGeN_3$-based HS demonstrates that the chemical composition of the nitride monolayer governs not only the absolute position of the conduction-band edge but also the sensitivity of the valence-band edge to the interface orientation.

The calculated work functions of the isolated monolayers follow the sequence $WS_2$ (5.47 eV) < $MoS_2$ (5.97 eV) < $NbGeN_3$ (7.01 eV) < $TaGeN_3$ (7.17 eV), revealing a pronounced difference between the two material families. The calculated values for the TMDC monolayers are consistent with previously reported theoretical and experimental values [40,41]. Upon heterostructure formation, the work functions range from 5.38 to 6.07 eV and are generally closer to those of the isolated TMDC monolayers (Figure 6c). Consistent with the orientation-dependent reduction in the ionization potential, the calculated work functions systematically decrease upon reversing the orientation of the nitride monolayer. The reductions amount to 70–185 meV for the $NbGeN_3$-based

HS and 261–377 meV for their $TaGeN_3$-based counterparts, with the largest modulation obtained for $WS_2/TaGeN_3$ (Figure 6d).

Despite the structural asymmetry of the nitride monolayers, the electrostatic potential profiles of the investigated heterostructure do not exhibit a pronounced difference between the vacuum levels on opposite sides of the slab. The orientation-dependent band-edge shifts occur alongside systematic changes in the interlayer separation, with the $TaGeN_3$-based systems exhibiting both larger structural changes and stronger electronic responses. This suggests an interplay between the interface geometry and its electronic environment.

### 3.5 Band-edge alignment and optical properties for photocatalytic applications

The possibility of selectively engineering IPs and EAs, together with the spatial separation of the electronic band-edge states, motivated us to investigate the studied heterostructures for photocatalytic applications. In particular, photocatalytic water splitting requires both efficient photogeneration of charge carriers and suitable energetic alignment of the electronic band edges with the redox potentials of water [42–44]. At pH = 0, the CBM must lie above the hydrogen evolution reaction (HER) potential of -4.44 eV, whereas the VBM must lie below the oxygen evolution reaction (OER) potential of -5.67 eV, with both energies referenced to the vacuum level. Equivalently, the EA must be smaller than 4.44 eV and the IP must exceed 5.67 eV. Figure 7 compares the vacuum-referenced band-edge positions of the isolated monolayers and their corresponding HS with the water redox potentials together with the energetic margins for the HER and OER, defined as:

$$\Delta \text{HER} = 4.44 \text{ eV} - \text{EA} \qquad (4)$$

and

$$\Delta \text{OER} = \text{IP} - 5.67 \text{ eV}, \qquad (5)$$

respectively, where positive values indicate favorable band-edge alignment for the corresponding half-reaction. All investigated HS exhibit ionization potentials exceeding 5.67 eV, indicating favorable energetic alignment for water oxidation. In contrast, only the $TaGeN_3$-based HS possess EA smaller than 4.44 eV and thus formally satisfy the band-edge alignment criteria for both half-reactions.

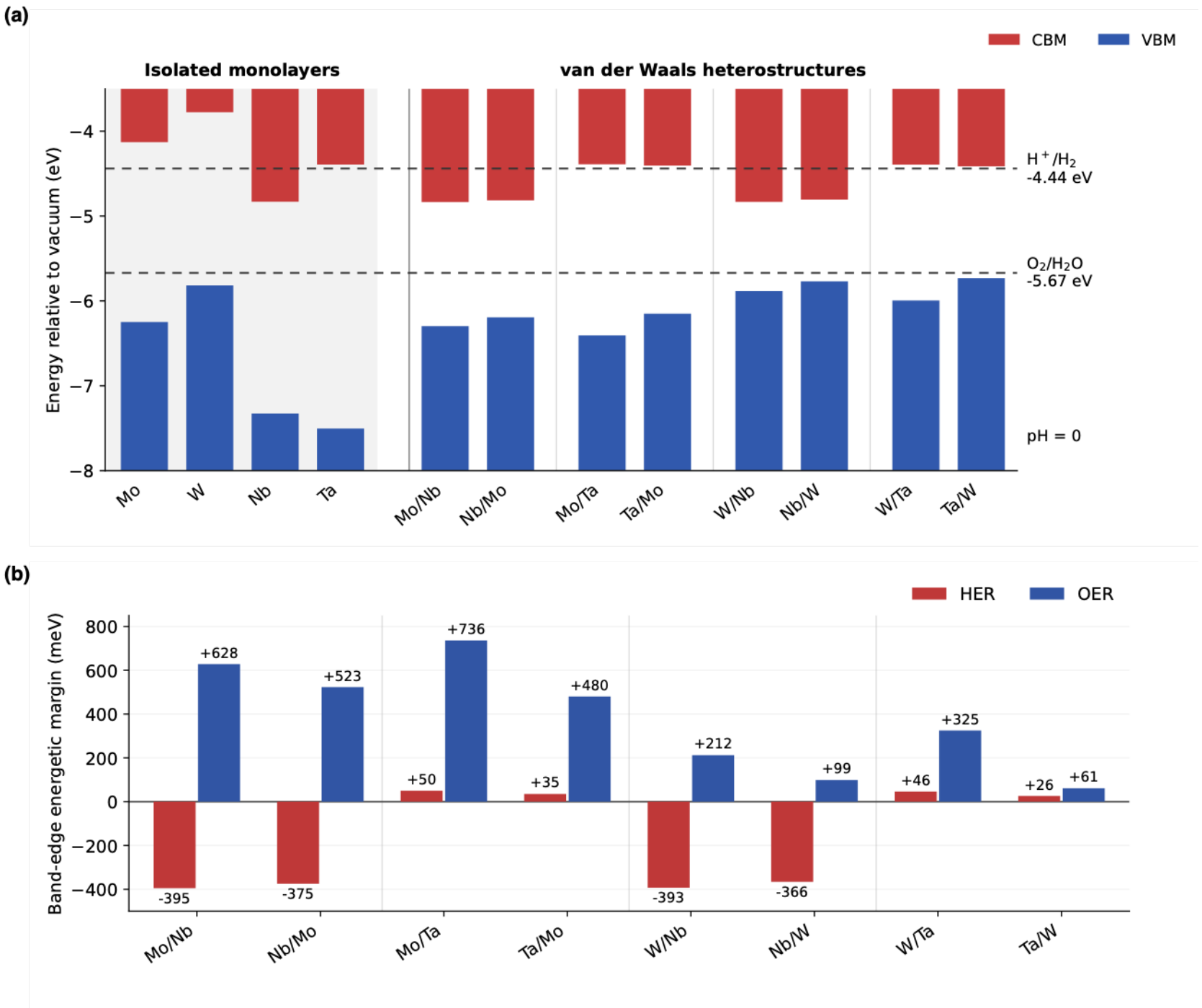

**Figure 7.** (a) Vacuum-referenced CBM (red) and VBM (blue) of the isolated $MX_2$ and $M'AN_3$ monolayers and their corresponding vdW HS in both interface orientations, calculated at the HSE06+SOC level. The horizontal dashed lines indicate the thermodynamic redox potentials for hydrogen evolution ($H^+/H_2$, −4.44 eV) and oxygen evolution ($O_2/H_2O$, −5.67 eV) at pH = 0. (b) Corresponding energetic margins for the HER (red) and OER (blue). Positive values indicate favorable band-edge alignment for the respective half-reaction. While all investigated HS satisfy the energetic criterion for water oxidation, only the $TaGeN_3$-based systems formally satisfy the band-edge alignment criteria for both half-reactions.

The calculated energetic margins are summarized in Figure 7b. For the $NbGeN_3$-based HS, the HER margins remain negative, ranging from −395 to −366 meV, irrespective of the TMDC monolayer and interface orientation. Replacing Nb with Ta shifts the CBM towards higher energies, resulting in positive HER margins of 26–50 meV. The corresponding OER margins of the $TaGeN_3$-based HS range from 61 to 736 meV, depending on the material composition and interface orientation. Among the investigated interfaces, $MoS_2/TaGeN_3$ in the HS I configuration exhibits the most favorable combined band-edge alignment, with HER and OER margins of 50 and 736 meV, respectively.

The selective modulation of the absolute electronic energy levels provides a direct means of controlling these energetic margins. The elemental composition of the nitride monolayer primarily determines the energetic feasibility of HER through its influence on the EA. In contrast, the TMDC monolayer and the interface orientation predominantly govern the energetic margin for water oxidation through their influence on the IP. Reversing the orientation of the nitride monolayer systematically reduces the energetic margin for water oxidation by 105–264 meV, while modifying the HER margin by no more than 27 meV. Consequently, the structural asymmetry of the nitride monolayer introduces an additional degree of freedom for selectively tuning the energetic driving force available for oxidation without substantially modifying that for reduction.

Although all the $TaGeN_3$-based systems formally satisfy the band-edge alignment requirements for overall water splitting, the small HER margins should be taken with caution. These values are comparable to the thermal energy at room temperature and may fall within the uncertainties associated with calculated absolute band-edge positions. Furthermore, semiconductor–electrolyte interactions, excitonic effects, reaction overpotentials, and surface reaction kinetics may substantially influence the actual photocatalytic performance. The calculated band-edge alignment should therefore be regarded as an initial screening criterion rather than direct evidence of photocatalytic activity.

In addition to favorable band-edge alignment, efficient light absorption is essential for the photogeneration of charge carriers. Conventional photocatalysts, such as $TiO_2$, absorb predominantly in the ultraviolet region [42,44], motivating the development of materials with enhanced optical response across the solar spectrum. The calculated optical absorption spectra of the constituent monolayers and their corresponding HS, obtained at the HSE06+SOC level, are shown in Figure 8 and Figure S13. Owing to the nearly identical optical responses along the two in-plane directions, only the results for light polarized along the x-direction are shown.

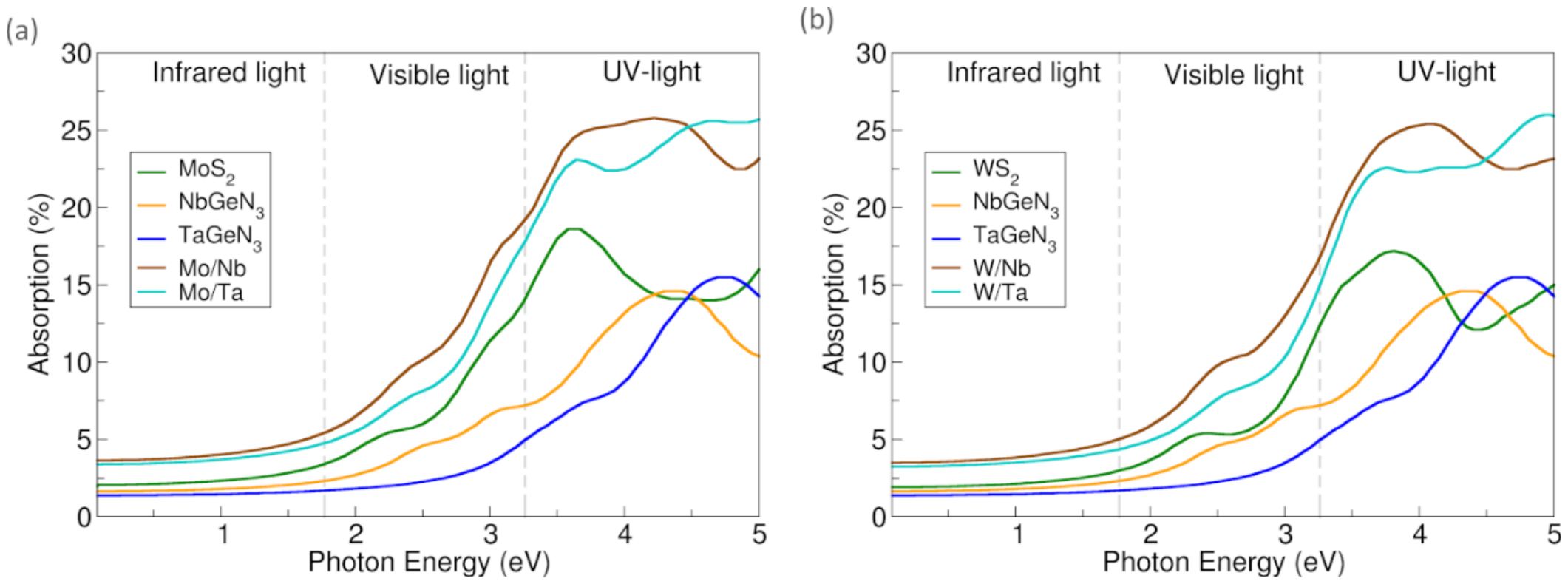

**Figure 8.** Calculated optical absorption spectra along the x-direction of (a) $MoS_2/NbGeN_3$, and $MoS_2/TaGeN_3$, and (b) $WS_2/NbGeN_3$ and $WS_2/TaGeN_3$ in HS I forms at the HSE06 level. HS exhibits enhanced absorption across the ultraviolet and visible regions compared to their constituent monolayers, indicating strong interlayer light-matter interactions.

Figure 8a compares the optical absorption spectra of the $MoS_2$-based HS I with those of the corresponding isolated monolayers, whereas Figure 8b shows the analogous results for the $WS_2$-based systems. The spectra exhibit absorption features extending across the visible and ultraviolet regions. Compared with the isolated monolayers, HS generally exhibit enhanced absorption, particularly in the ultraviolet region, with the $NbGeN_3$-based systems reaching calculated absorption values of approximately 25%. The enhanced optical response may originate from the combined contributions of electronic transitions within the constituent monolayers and modifications of the optical transition strengths upon HS formation. Given the predominantly layer-localized character of the electronic band-edge states, the enhancement cannot be attributed exclusively to increased interlayer hybridization or charge transfer.

Although the investigated HS exhibit indirect fundamental band gaps, higher-energy direct optical transitions contribute to their absorption spectra. Their broad optical response, together with the spatially and momentum-indirect type-II band alignment, represents a potentially favorable combination for light harvesting and spatial separation of photogenerated charge carriers. Similar trends are observed for the additional interface configurations shown in Figure S13.

Overall, the investigated $MX_2/M'AN_3$ HS combine tunable absolute electronic energy levels, robust type-II band alignment, and optical absorption extending across the visible and ultraviolet regions. The complementary roles of the TMDC and nitride constituents, together with the additional tunability introduced by the interface orientation, provide a platform for engineering the energetic requirements of optoelectronic and photocatalytic applications.

## 4 Conclusion

In summary, using first-principles calculations, we systematically investigated the structural stability, electronic properties, absolute band-edge positions, and optical response of $MX_2/M'AN_3$ van der Waals heterostructures. All investigated systems are dynamically stable and exhibit spatially and momentum-indirect type-II band alignment, providing favorable conditions for the separation of photogenerated charge carriers.

Chemical composition and interface orientation emerge as complementary degrees of freedom for selective electronic structure engineering. While the electron affinity is primarily governed by the nitride monolayer, the ionization potential exhibits sensitivity to the orientation of this asymmetric material. Reversing that orientation enables modulation of the electronic band gap, ionization potential, and calculated work function by up to 283, 264, and 377 meV, respectively, while largely preserving the electron affinity and spin–orbit-induced valence-band splitting.

All investigated heterostructures exhibit favorable band-edge alignment for water oxidation, whereas the $TaGeN_3$-based systems formally satisfy the energetic requirements for both water-splitting half-reactions. Together with their enhanced optical absorption across the visible and ultraviolet regions, these properties indicate their potential for optoelectronic and photocatalytic applications.

More generally, our findings demonstrate that exploiting the intrinsic structural asymmetry of individual monolayers provides an additional route towards selective band-edge engineering in van der Waals heterostructures without altering their chemical composition or fundamental type-II band alignment.

# Supporting Material:

# Beyond Composition: Orientation-Controlled Band-Edge Engineering in van der Waals Heterostructures

**Umm-e-Hani[1,2] and Agnieszka Beata Kuc[1,2,*]**

[1] Center for Advanced Systems Understanding, Conrad-Schiedt-Straße 20, 02826, Görlitz, Germany
[2] Helmholtz-Zentrum Dresden-Rossendorf, HZDR, Bautzner Landstrasse 400, 01328 Dresden, Germany

*Author to whom any correspondence should be addressed.

**E-mail:** a.kuc@hzdr.de

## 1 Supporting Figures

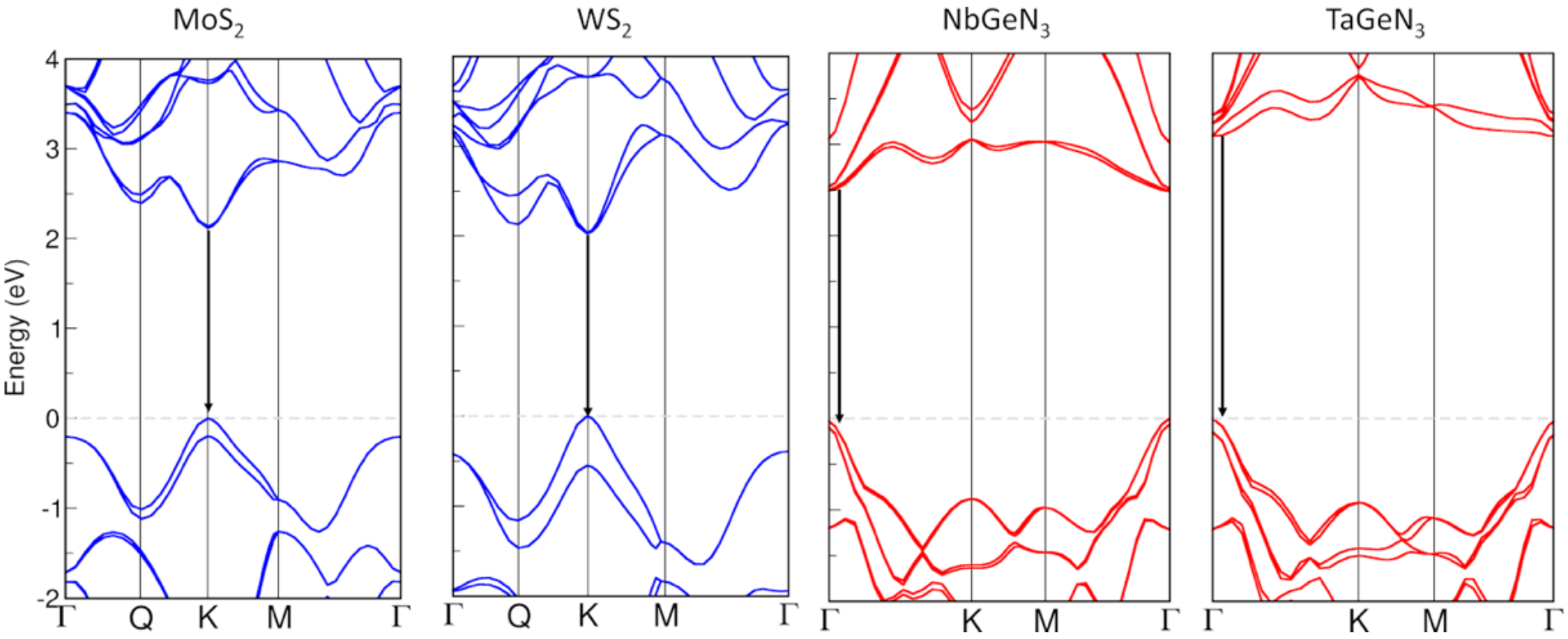

**Figure S1.** Electronic band structures of (a) $MoS_2$, (b) $WS_2$, (c) $NbGeN_3$ and (d) $TaGeN_3$ monolayers considered in this study. The Fermi level is set at the valence band and shifted to zero energy. The arrows indicate the smallest value of the direct band gap for each system.

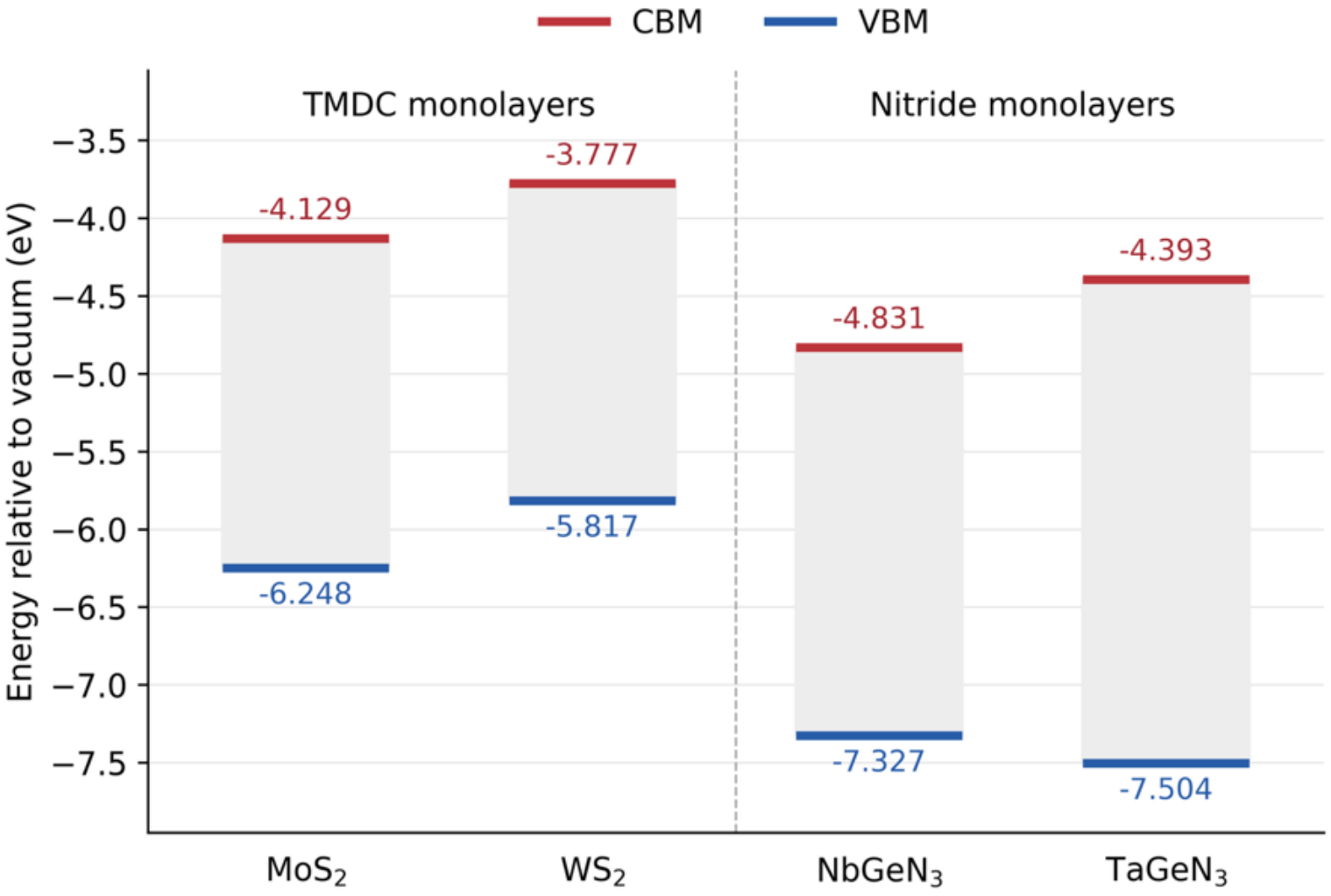

**Figure S2.** Vacuum-referenced band-edge positions of the isolated $MoS_2$, $WS_2$, $NbGeN_3$, and $TaGeN_3$ monolayers calculated at the HSE06+SOC level. Red and blue horizontal lines indicate the CBM and VBM, respectively. The staggered band-edge alignment between the TMDC and nitride monolayers suggests the formation of type-II HS upon their combination.

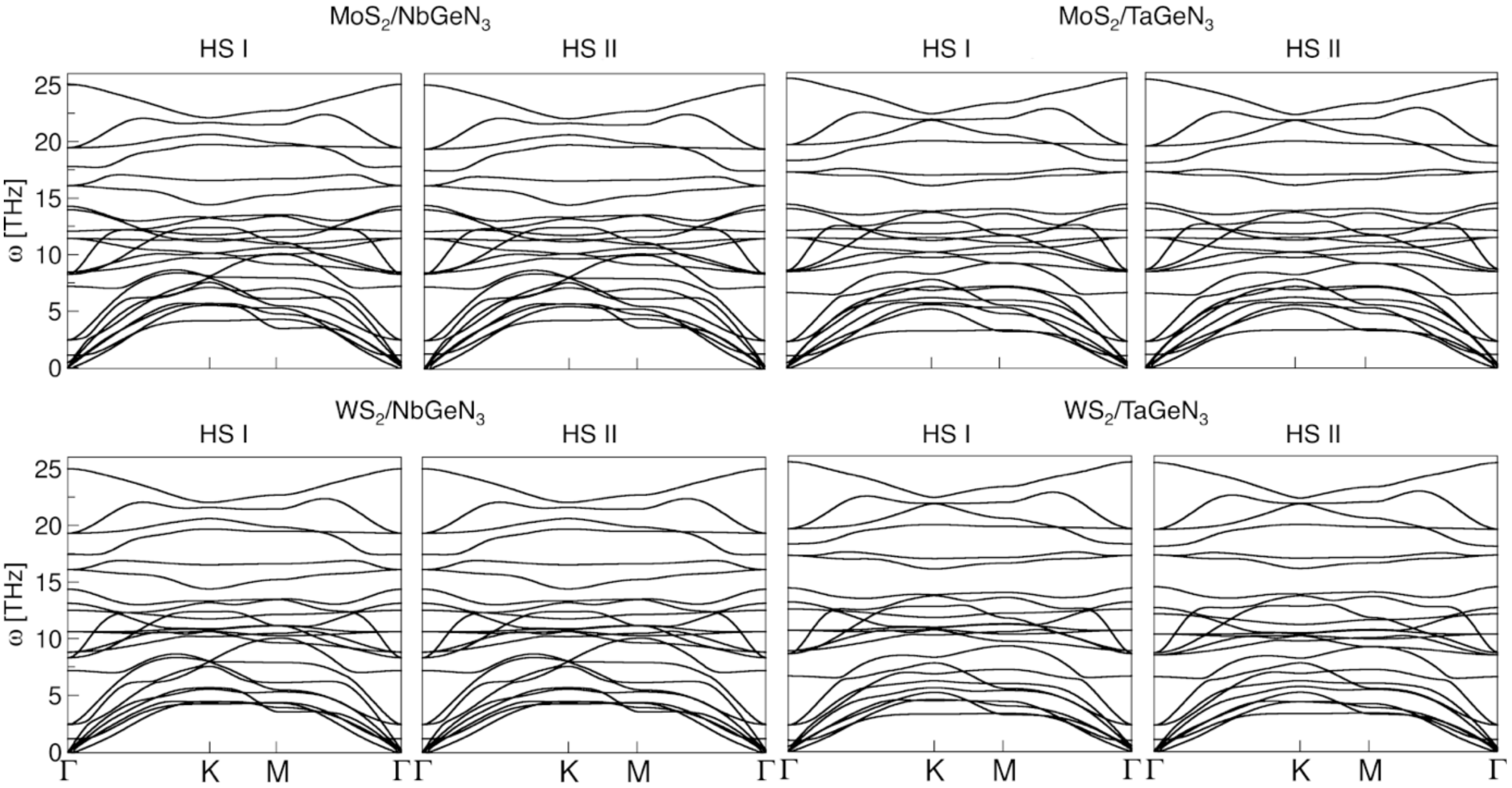

**Figure S3.** Phonon dispersion relations of all studied heterostructures.

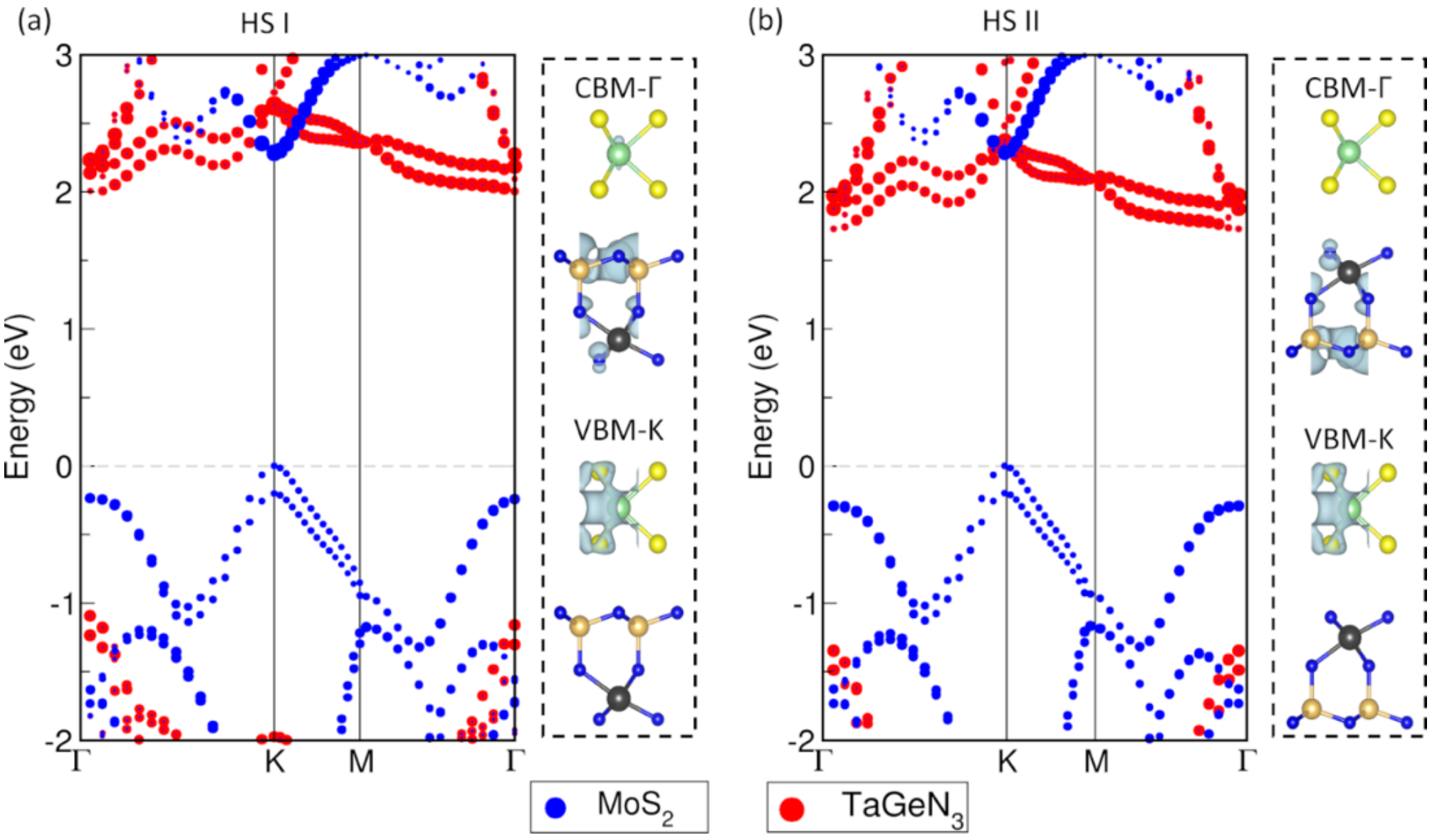

**Figure S4.** Projected electronic band structures on the layers and partial charge density plots of $MoS_2/TaGeN_3$ in (a) HS I and (b) HS II forms. The Fermi level is set at the valence band and shifted to zero energy. Partial charge densities for the CBM and VBM highlight spatial charge separation across layers, indicating type-II band alignment.

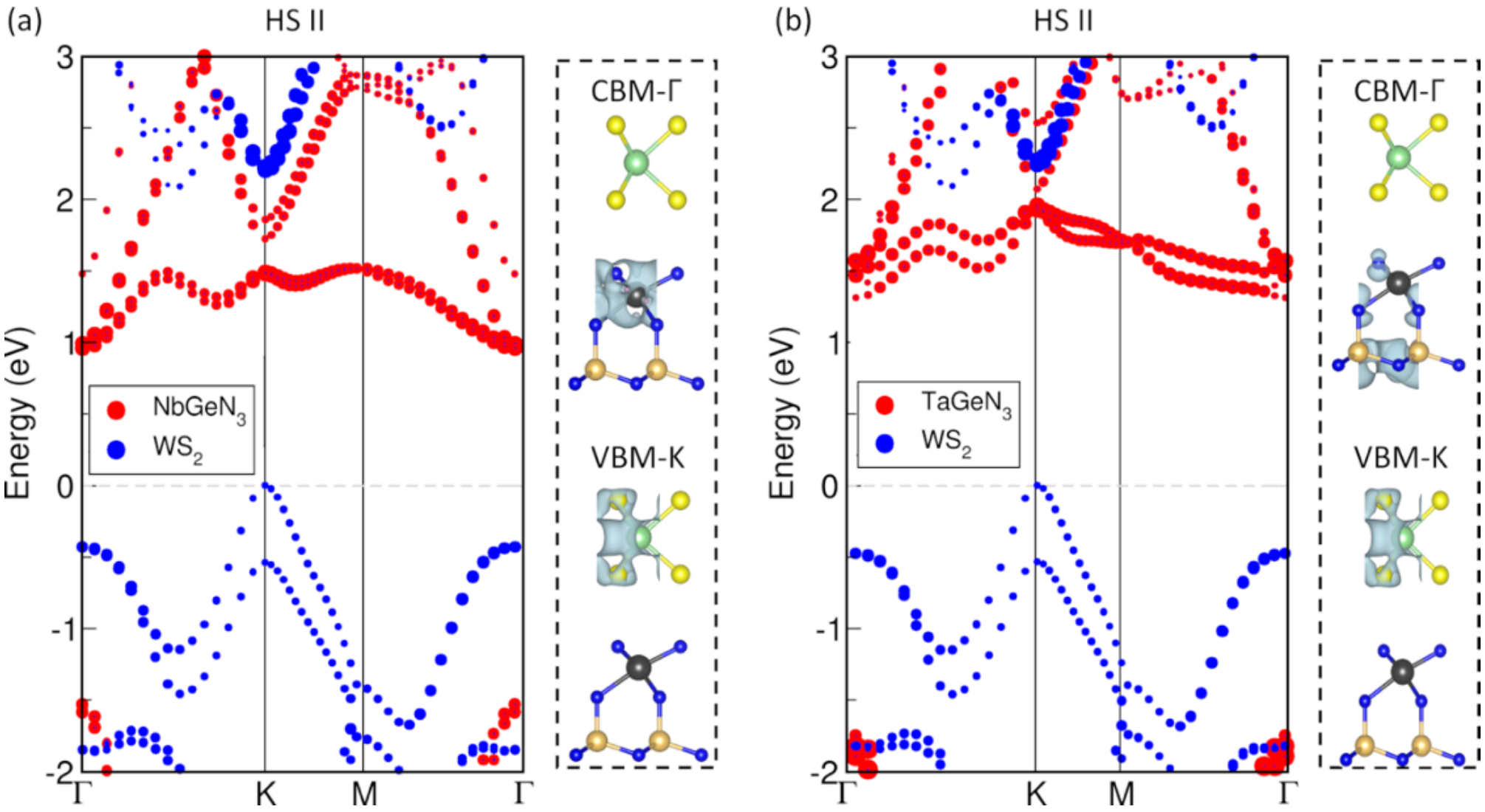

**Figure S5.** Projected electronic band structures on the layers and partial charge density plots of (a) $NbGeN_3/WS_2$ and (b) $TaGeN_3/WS_2$ heterostructures. The Fermi level is set at the valence band and shifted to zero energy. Partial charge densities for the CBM and VBM highlight spatial charge separation across layers, indicating type-II band alignment.

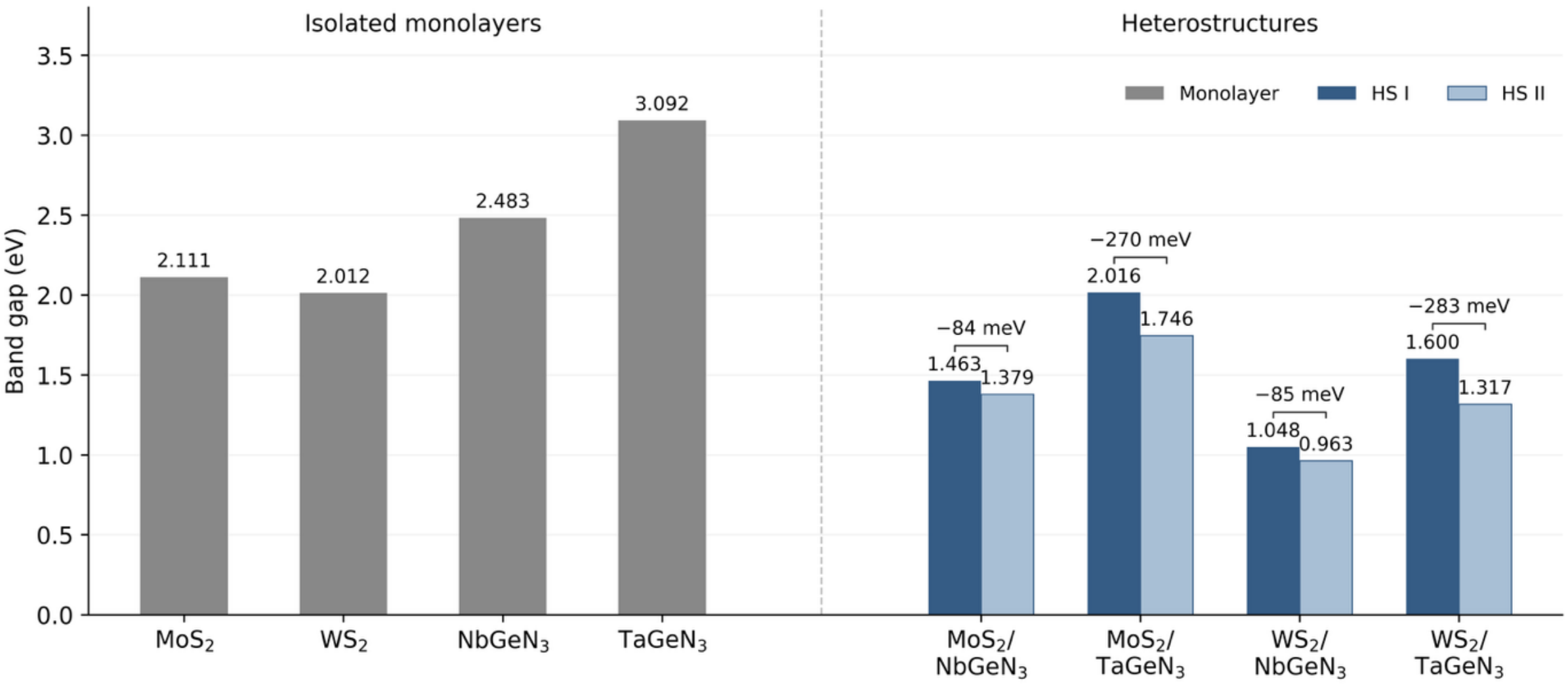

**Figure S6.** Electronic band gaps of the isolated $MoS_2$, $WS_2$, $NbGeN_3$, and $TaGeN_3$ monolayers and their corresponding vdW HS, calculated at the HSE06+SOC level. The isolated monolayers exhibit direct band gaps, whereas all investigated HS exhibit indirect band gaps. Grey bars represent the isolated monolayers, while dark and light blue bars correspond to interface orientations HS I and HS II, respectively. The orientation-induced band-gap reductions are indicated above each pair of bars, highlighting the stronger sensitivity of the $TaGeN_3$-based HS to the interface orientation.

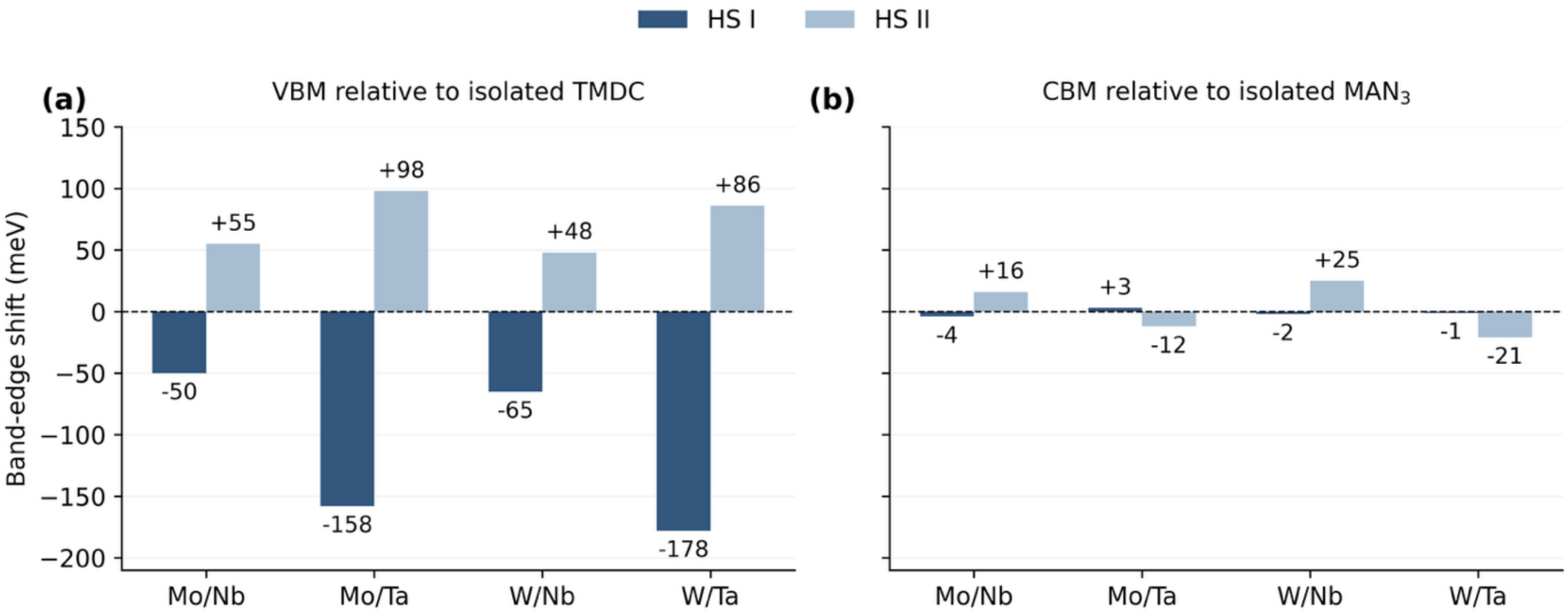

**Figure S7.** Shifts of the vacuum-referenced (a) VBM and (b) CBM of $MX_2/M'AN_3$ vdW HS relative to their corresponding isolated TMDC and $MAN_3$ monolayers, respectively, calculated at the HSE06+SOC level. Dark and light blue bars represent interface orientations HS I and HS II, respectively. Positive and negative values indicate upward and downward shifts of the respective band edges. The identical energy scales highlight the pronounced orientation-dependent modulation of the TMDC-derived VBM, in contrast to the largely preserved nitride-derived CBM.

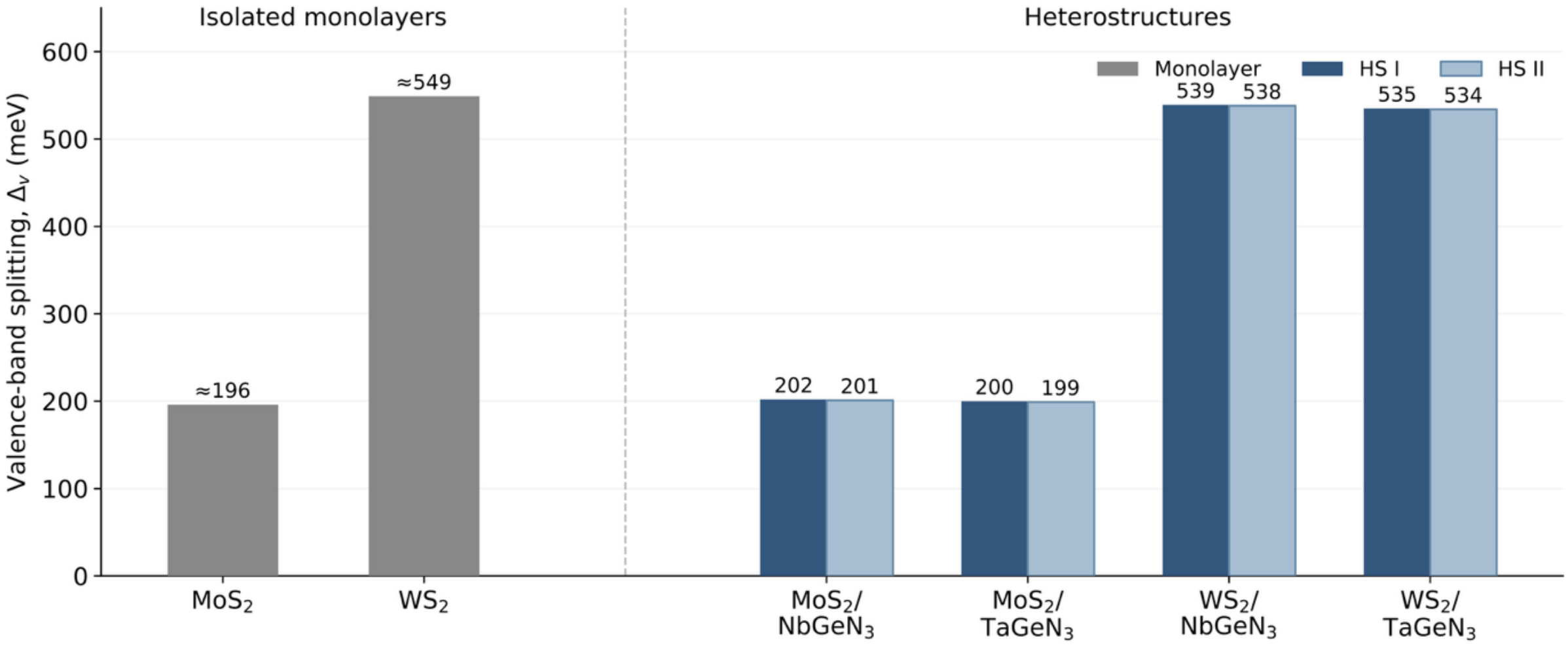

**Figure S8.** Spin–orbit-induced valence-band splitting ($\Delta_V$) at the K point of the isolated $MoS_2$ and $WS_2$ monolayers and their corresponding $MX_2/M'AN_3$ vdW HS, calculated at the HSE06+SOC level. Grey bars represent the isolated monolayers, while dark and light blue bars correspond to the HS I and HS II interface orientations, respectively. The characteristic spin–orbit splitting of the TMDC constituents is largely preserved upon HS formation and is practically insensitive to the interface orientation.

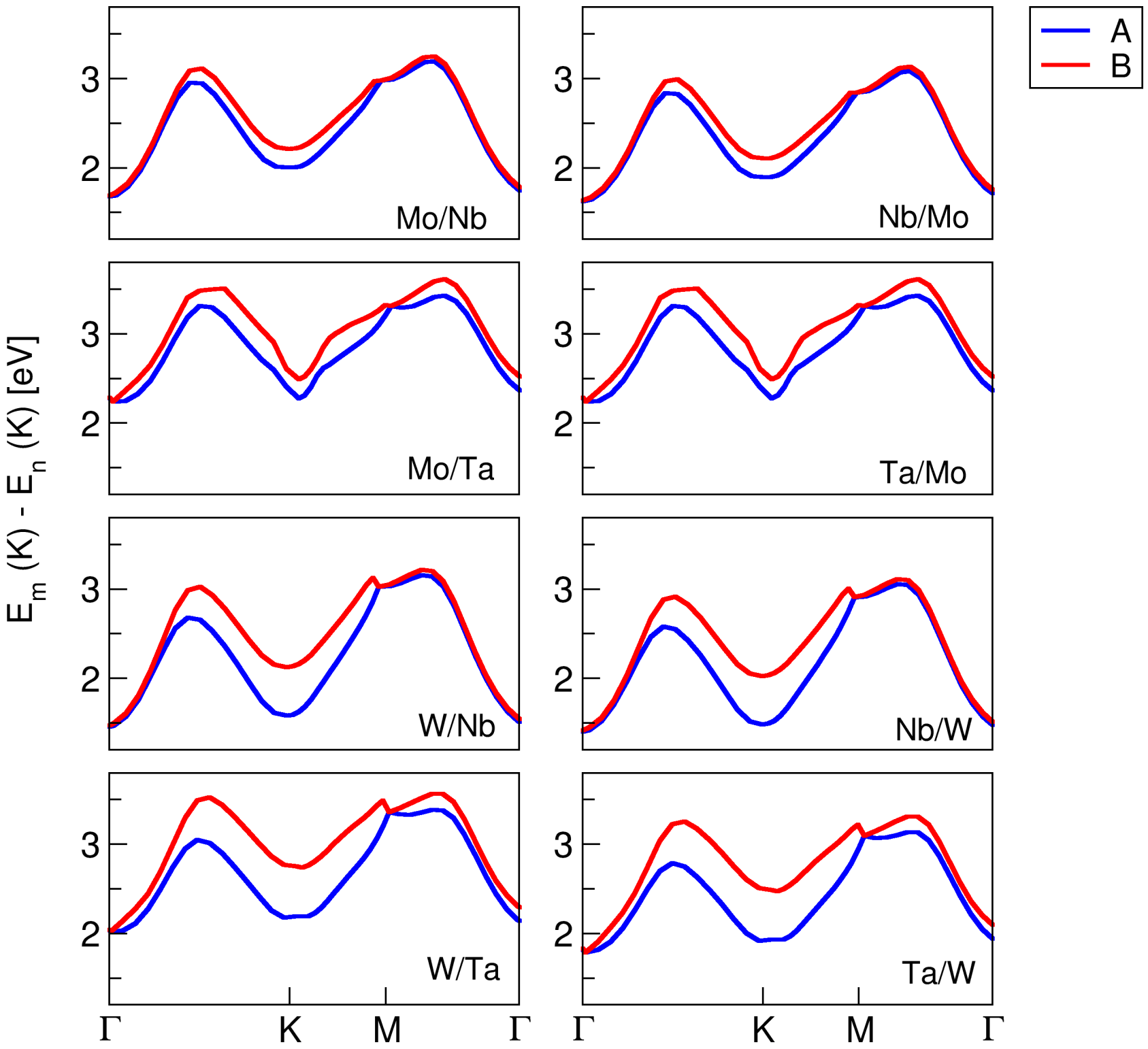

**Figure S9.** Energy difference $E_m(k)−E_n(k)$ plots (differences between the VBM and CBM - A, and VBM-1 and CBM+1 - B) for all the compounds calculated at the HSE06 level of theory with SOC.

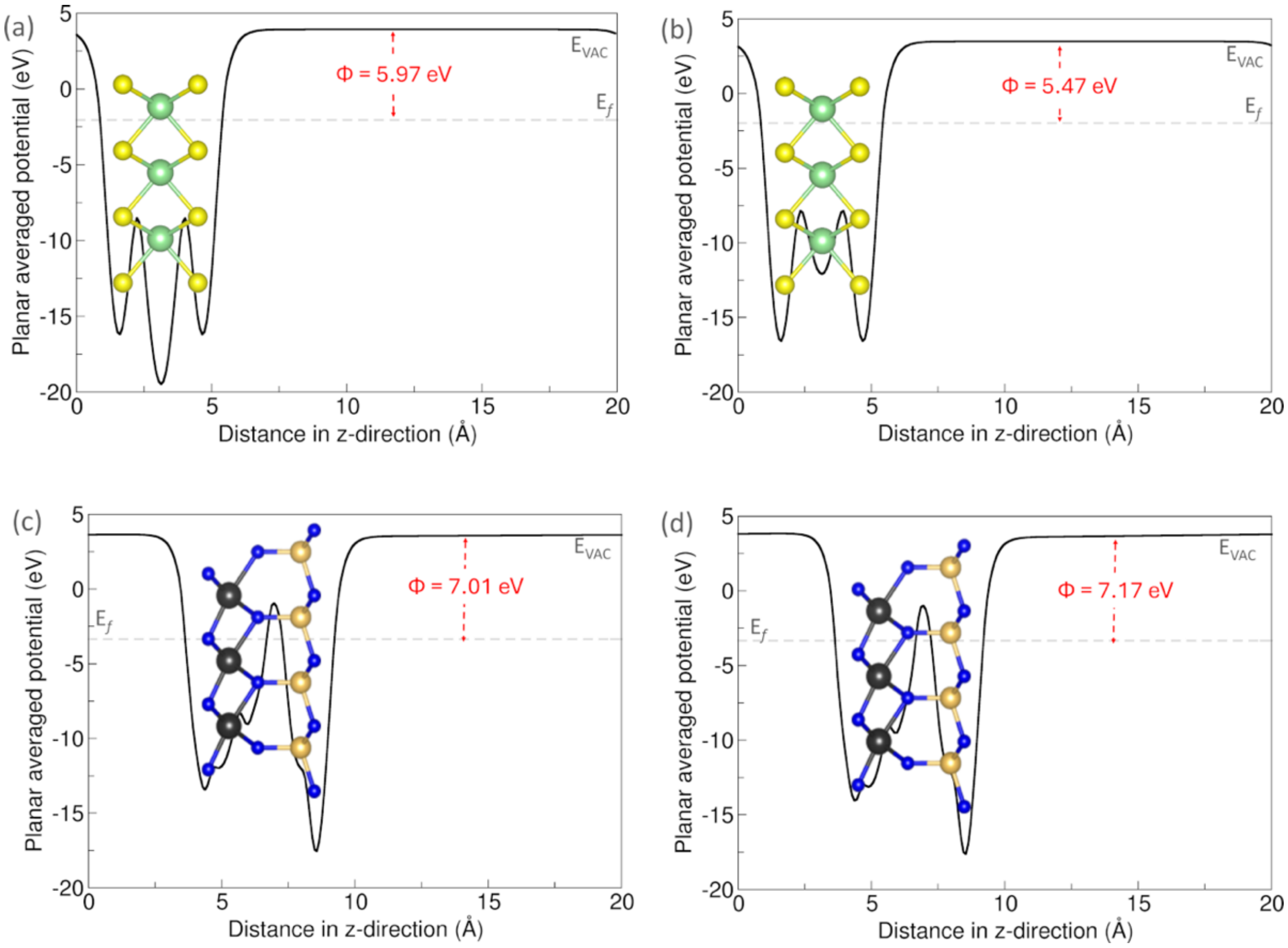

**Figure S10.** Planar-averaged electrostatic potential profiles for (a) $MoS_2$, (b) $WS_2$, (c) $NbGeN_3$, and (d) $TaGeN_3$ monolayers.

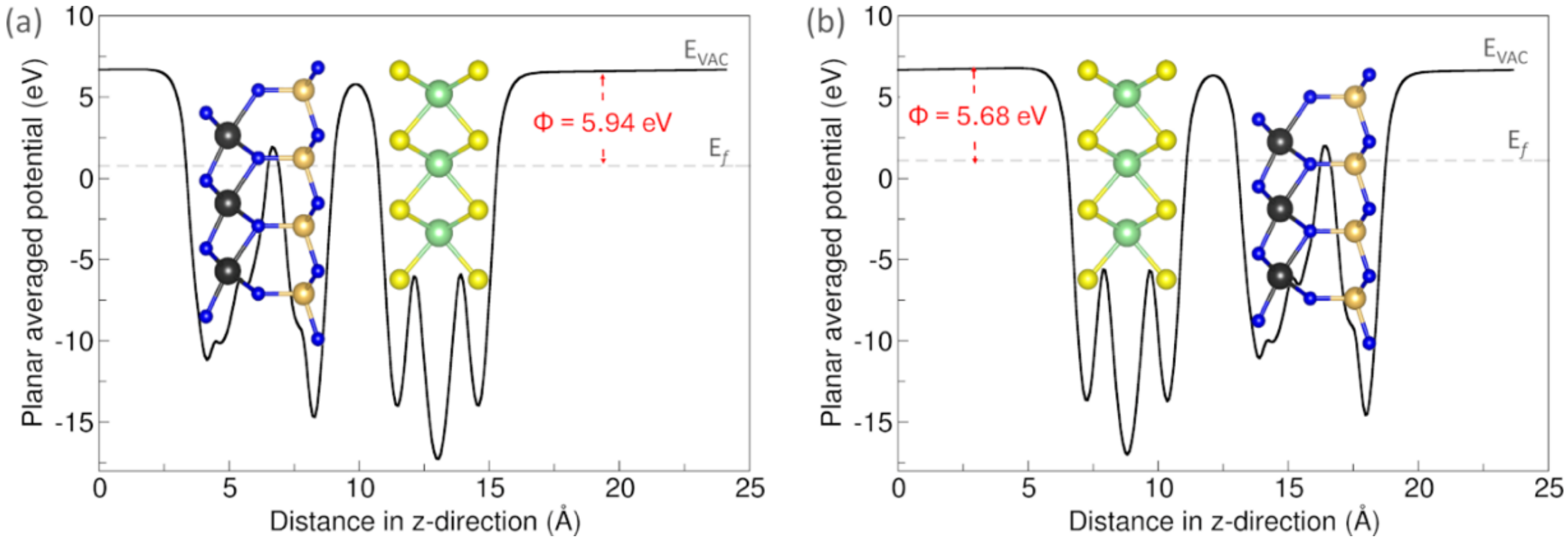

**Figure S11.** Planar-averaged electrostatic potential profiles along the z-direction and the work function values for $MoS_2/TaGeN_3$ in (a) HS I and (b) HS II forms. The potential drop highlights charge redistribution effects and the directionality of built-in electric fields across the heterostructures.

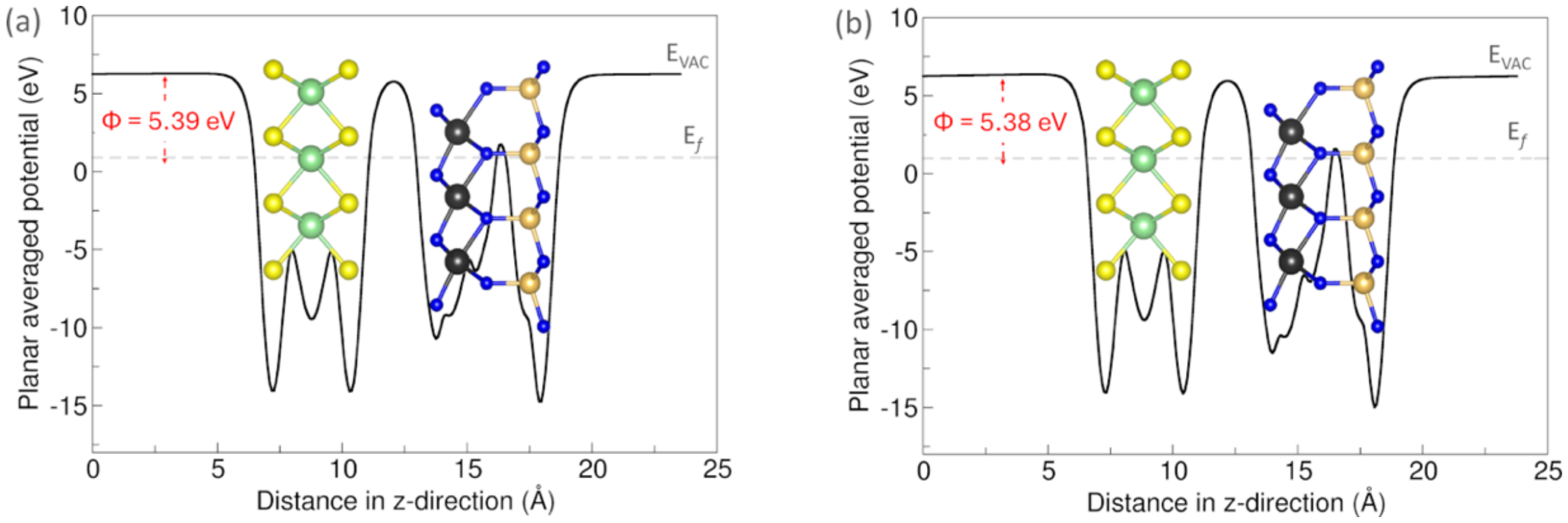

**Figure S12.** Planar-averaged electrostatic potential profiles along the z-direction and the work function values for HS II forms of (a) $WS_2/NbGeN_3$ and (b) $WS_2/TaGeN_3$. The potential drop highlights charge redistribution effects and the directionality of built-in electric fields across the heterostructures.

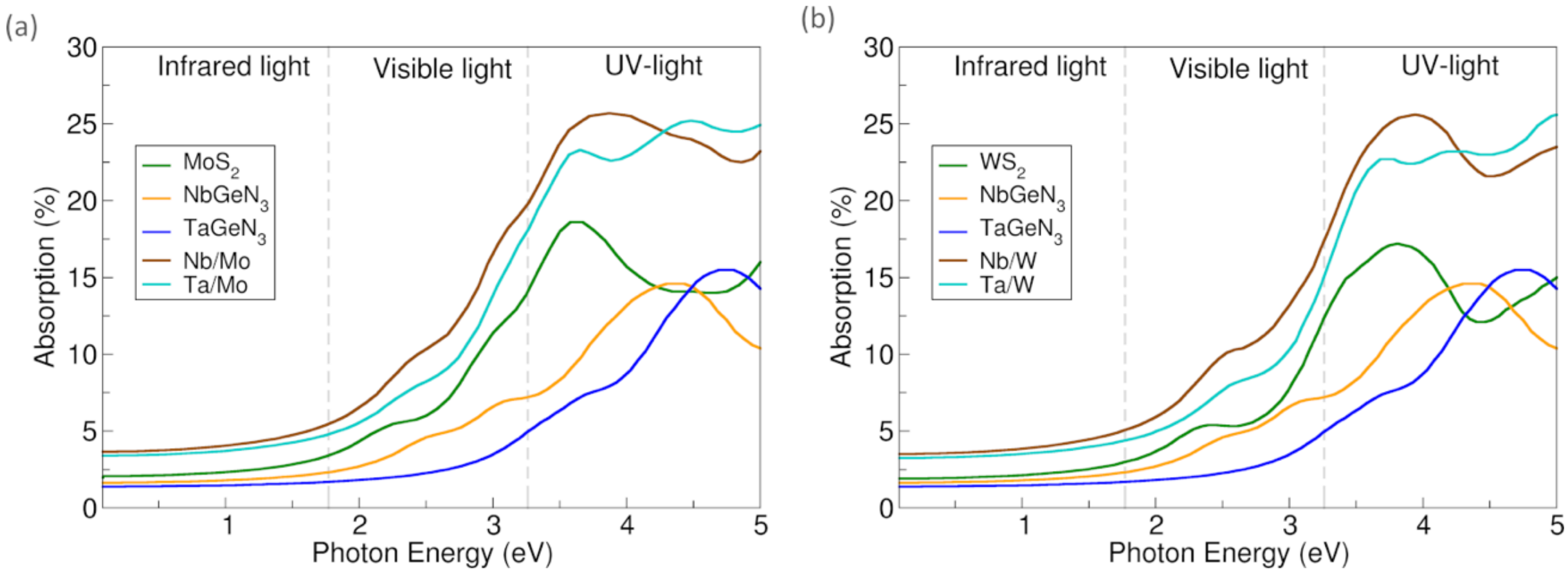

**Figure S13.** Calculated optical absorption spectra along the x-direction of (a) $MoS_2/NbGeN_3$ and $MoS_2/TaGeN_3$, and (b) $WS_2/NbGeN_3$ and $WS_2/TaGeN_3$ in HS II forms at the HSE06 level. HS exhibit enhanced absorption across the ultraviolet and visible regions compared to their constituent monolayers, indicating strong interlayer light-matter interactions.

# 2 Supporting Tables

**Table S1.** Calculated lattice constants ($a, b$), interlayer distances ($d$), band gaps ($E_g$) and band edge positions (CBM and VBM), and the Fermi levels ($E_F$) calculated with respect to vacuum of the optimized monolayers and heterostructures. The electronic properties are obtained at the HSE06+SOC level.

| Structure | HS type | $a=b$ (Å) | $d$ (Å) | $E_g$ (eV) | CBM (eV) | VBM (eV) | $E_F$ (eV) |
|---|---|---|---|---|---|---|---|
| $MoS_2$ | - | 3.166 | - | 2.111 | -4.129 | -6.248 | -5.969 |
| $WS_2$ | - | 3.170 | - | 2.012 | -3.777 | -5.817 | −5.471 |
| $NbGeN_3$ | - | 3.128 | - | 2.483 | -4.831 | -7.327 | −7.006 |
| $TaGeN_3$ | - | 3.117 | - | 3.092 | -4.393 | -7.504 | −7.172 |
| $MoS_2/NbGeN_3$ | I | 3.139 | 2.988 | 1.463 | -4.835 | -6.298 | −6.071 |
| | II | 3.136 | 3.112 | 1.379 | -4.815 | -6.193 | −5.886 |
| $MoS_2/TaGeN_3$ | I | 3.130 | 2.972 | 2.016 | -4.390 | -6.406 | −5.944 |
| | II | 3.129 | 3.128 | 1.746 | -4.405 | -6.150 | −5.682 |
| $WS_2/NbGeN_3$ | I | 3.140 | 2.982 | 1.048 | -4.833 | -5.882 | −5.464 |
| | II | 3.138 | 3.112 | 0.963 | -4.806 | -5.769 | −5.393 |
| $WS_2/TaGeN_3$ | I | 3.132 | 2.972 | 1.600 | -4.394 | -5.995 | −5.764 |
| | II | 3.130 | 3.224 | 1.317 | -4.414 | -5.731 | −5.386 |

**Table S2.** Calculated ionization potentials (IP), electron affinities (EA), and work functions ($\Phi$) of the optimized monolayers and heterostructures. The electronic properties are obtained at the HSE06+SOC level.

| Structure | HS type | IP (eV) | EA (eV) | $\Phi$ (eV) |
|---|---|---|---|---|
| $MoS_2$ | - | 6.248 | 4.129 | 5.969 |
| $WS_2$ | - | 5.817 | 3.777 | 5.471 |
| $NbGeN_3$ | - | 7.327 | 4.831 | 7.006 |
| $TaGeN_3$ | - | 7.504 | 4.393 | 7.172 |
| $MoS_2/NbGeN_3$ | I | 6.298 | 4.835 | 6.071 |
| | II | 6.193 | 4.815 | 5.886 |
| $MoS_2/TaGeN_3$ | I | 6.406 | 4.390 | 5.944 |
| | II | 6.150 | 4.405 | 5.683 |
| $WS_2/NbGeN_3$ | I | 5.882 | 4.833 | 5.464 |
| | II | 5.769 | 4.806 | 5.393 |
| $WS_2/TaGeN_3$ | I | 5.995 | 4.394 | 5.764 |
| | II | 5.731 | 4.414 | 5.386 |